\documentclass[10pt,twocolumn]{article}
\usepackage[T1]{fontenc}
\usepackage[utf8]{inputenc}
\usepackage[margin=0.75in,columnsep=0.25in]{geometry}
\usepackage{amsmath,amsthm}
\usepackage{newtxtext,newtxmath}
\usepackage{booktabs,tabularx,array}
\usepackage{xcolor}
\usepackage{enumitem}
\usepackage{xurl}
\usepackage{float}
\usepackage[hidelinks]{hyperref}
\usepackage{tikz}
\usetikzlibrary{arrows.meta,calc,decorations.pathreplacing}
\definecolor{stateC}{HTML}{56B4E9}  %
\definecolor{slowC}{HTML}{D55E00}   %
\definecolor{opC}{HTML}{E69F00}     %
\definecolor{linkC}{HTML}{009E73}   %
\definecolor{readC}{HTML}{CC79A7}   %
\definecolor{audC}{HTML}{0072B2}    %
\setlist{nosep,leftmargin=*}

\newtheorem{theorem}{Theorem}
\newtheorem{proposition}[theorem]{Proposition}
\newtheorem{lemma}[theorem]{Lemma}
\newtheorem{corollary}[theorem]{Corollary}
\newtheorem{conjecture}{Conjecture}
\theoremstyle{definition}
\newtheorem{definition}{Definition}
\newtheorem{assumption}{Assumption}
\newtheorem{chainassumptioninner}{Assumption}
\newenvironment{chainassumption}[1]{\renewcommand\thechainassumptioninner{#1}\chainassumptioninner}{\endchainassumptioninner}
\theoremstyle{remark}

\newcommand{\Bin}{\mathrm{Bin}}
\newcommand{\Prob}{\mathbb{P}}
\newcommand{\E}{\mathbb{E}}
\newcommand{\fast}{\mathsf{F}}
\newcommand{\tslow}{t_{\mathrm{slow}}}
\newcommand{\pchal}{p_{\mathrm{chal}}}
\newcommand{\prej}{p_{\mathrm{rej}}}
\newcommand{\bfresh}{\beta_{\mathrm{fresh}}}

\newif\ifshowcomments
\showcommentsfalse
\definecolor{lucacolor}{RGB}{0,114,178}    %
\definecolor{pascalcolor}{RGB}{213,94,0}   %
\definecolor{waynecolor}{RGB}{0,158,115}   %

\usepackage[normalem]{ulem}

\title{Resource Accounting for AI Verification:\\ A Model of Memory and Link Exhaustion}
\author{%
Luca Zanolini\\ Independent researcher\\ \texttt{lucazanolini1992@gmail.com}
\and
Pascal Berrang\\ Singapore AI Safety Hub (SASH)\\ \texttt{pascal@aisafety.sg}
\and
Wayne Tee\\ Singapore AI Safety Hub (SASH)\\  \texttt{wayne@aisafety.sg}
\and
Davide Crapis\\ dAI Team, Ethereum Foundation\\ \texttt{davide.crapis@ethereum.org}}

\date{}

\begin{document}
\maketitle

\begin{abstract}
One approach to verifying how AI compute is used is compute accounting: evidence that a datacenter's
accelerators (e.g., GPUs) do only what their operator declares. Cloud customers, decentralised compute networks and parties who sign agreements on AI compute may all want such evidence. Two software-only checks have been proposed. Memory exhaustion times random challenges that an honest accelerator answers by reading its memory, to show that the memory holds only the declared workload. Link exhaustion fills the link into the accelerator with data from the auditor, to leave little bandwidth for bringing in hidden work. The original proposals come without an analysis of their false-positive and false-negative rates.

We give a general model of timed memory challenges covering both checks. For each way an adversary may hold the memory, such as in slower storage, compressed, or recomputed on demand, the model lets a challenge state a lower bound on how long a correct answer takes. We show that, when delays have known bounds, a simple deadline test never rejects an honest
operator and is optimal against the worst-case adversary, and that challenges at unpredictable times extend detection to part-time cheating. We then analyse concrete challenges for memory and link exhaustion, giving conditions under which they detect
missing memory. On an H100 server, timing on the GPU detected offloading of as little as 1\% of the data to host
memory; timing from another machine was less reliable. An adversary that recomputed cheaply computable data could
sometimes evade detection, so guarantees must depend on the hardware's limits and on stored data that is costly to recompute.
\end{abstract}

\section{Introduction}\label{sec:intro}

One approach to verifying how AI compute is used is \emph{compute
accounting}: evidence that a datacenter's accelerators (e.g., GPUs) are used for what their operator declares, leaving
too little for hidden work, such as a large training run~\cite{baker2025verifying,scher2025mechanisms}. Cloud
customers~\cite{cai2025substitution}, decentralised compute networks~\cite{nous2025psyche,arun2025verde} and parties who sign
agreements on AI compute~\cite{wasil2024verification} may all want such evidence. This evidence can come from trusted
hardware on or beside the chip~\cite{shavit2023chinchilla,petrie2025flexheg}, or from software-only checks, in which an
auditor learns what it can from outside. This paper studies software-only checks.

\emph{Memory exhaustion} is a software-only check of an accelerator's memory~\cite{sash2026memexh}. Its goal is to
show that a datacenter is \emph{full}: the accelerators' memory holds the \emph{state} of the declared workload, such
as a model's weights, and leaves no room for anything else. The auditor first counts the accelerators and their
memory, and the operator declares its workload and commits to its state. At random times, the auditor then sends a
challenge that the honest operator answers by reading that state, and times the answer. A correct answer is consistent
with the declared state, and its timing tests whether the state sits in the accelerator's memory rather than somewhere slower.
The count must be exact, since an accelerator missing from it is invisible to any memory test.

One of the challenges proposed for memory exhaustion is a \emph{chain} of dependent memory reads~\cite{sash2026memexh}. The challenge gives the first address, and each later address is computed by hashing the
content just read. Since each read must wait for the one before it, an adversary that has moved part of the state to
slower storage, to make room for hidden work such as training, should answer late. We use the chain as our running example.

Memory exhaustion does not stop an adversary from bringing hidden work in over the \emph{link} that connects each
accelerator to the rest of the server (e.g., PCI Express). An adversary whose accelerators hold the declared state can
keep other work in the server's main memory and stream it into the accelerator piece by piece. Each piece occupies
memory that the challenges do not read, such as space for temporary results, and is replaced by the next once it has
been used. \emph{Link exhaustion} targets this route: the auditor sends a stream of data that occupies most
of the link, and the accelerator writes it into a buffer that the same timed challenges read. Other routes, such as
hidden work that needs processing time but little memory, remain open; Section~\ref{sec:sash} discusses them.

Several groups have proposed or built timed memory challenges. The Singapore AI Safety Hub (SASH) has published VerificationArena, a testbed that combines both checks, with first results~\cite{sash2026arena,sash2026poc}.
Its challenges run many chains in parallel, and at each step each chain reads several addresses (\emph{fan-out}).
Petrie's research agenda describes a memory-state challenge in detail~\cite{petrie2026agenda}, a reference
architecture from the Machine Intelligence Research Institute has memory challenges as an optional
component~\cite{cankaya2026system}, and
Monfared et al.\ measured timed probes of whether data resides in the memory of a single GPU~\cite{monfared2026timing}.
Concurrently, Amodo Design built a prototype for inference on an H200, in which each read of a chain multiplies a
block of memory by a matrix, the stored data is encoded under GPU-specific keys, and the changing state is checked by
recomputation~\cite{amodo2026memacct}.

For these challenges to count as evidence, an auditor must know how often they err: how often they reject an honest
operator (a \emph{false positive}), and how often they accept an adversary that frees more than a given amount of
memory (a \emph{false negative}). Monfared et al.\ leave these rates, and a framework for
tests, to future work~\cite{monfared2026timing}. Amodo Design bound both rates for a test on the mean of capped answer times over many
challenges~\cite{amodo2026memacct}. Their guarantee about missing memory rests on an assumption: an operator
missing a given share of the data raises this capped mean by at least a given amount. They derive this amount from the
smallest slowdown that a read of displaced data caused in the attacks they tested.

Guarantees of this kind exist for a related problem, proofs of secure erasure. There, a device shows that it has
overwritten its memory with data that the verifier prescribes~\cite{perito2010secure,karvelas2014efficient}, and
Bursuc et al.\ time the challenges and prove such protocols secure against a device helped by a distant
conspirator~\cite{bursuc2024erasure}. Compute accounting differs in three ways: the state is the operator's own, some
of it may be held nearby at a cost, and the network delay is known only through stated assumptions (a \emph{timing
model}). Two questions are therefore open: how much memory can an adversary hide and still pass, and which timing
assumptions does such a guarantee need?

We address both questions with a general model of timed memory challenges. Its key idea is to separate what timing
can prove from what the hardware must provide. Before each challenge, the operator chooses its
\emph{representation}: where it keeps each part of the memory, and how it answers from there. An honest operator keeps
all of its state in the accelerator's memory, and the \emph{honest processing time} is the tightest lower bound on the
time it needs to compute an answer. Each representation has a \emph{time floor}, a lower bound on how long a correct answer
takes. Data that a representation leaves out of the accelerator's memory, its \emph{missing data}, should push this
floor above the honest processing time, and we use two kinds of rule for how far. On a single chain, every read of
missing data adds its own delay (a \emph{latency law}). With many chains in parallel, these delays can overlap, so we count only the time needed to bring in the missing data that the challenge reads (a \emph{throughput law}). With no missing data, both laws
give a floor of at most the honest processing time. Both are kinds of \emph{cost law}: a rule that gives the time floor of each
representation that a challenge covers. An \emph{instance} of our model is a challenge specified in full, including its
cost law.

The auditor's \emph{deadline test} rejects any answer that arrives after a deadline: the honest processing time plus
the slack that the auditor must leave for honest delays. An adversary passes only if the floor of its representation,
plus the smallest possible delay, fits within that deadline. Given a cost law and a timing model, we therefore bound how often a test
errs. The cost law itself must come from the hardware's limits and from storing the data in a form that is costly to
recompute. Our measurements show why testing only against known attacks is not enough.

\paragraph{Contributions.}
\begin{itemize}
\item In Section~\ref{sec:model}, we define the model: the accelerator's memory and its link as resources, the
representations an adversary may choose, cost laws and timing models, and a protocol that accepts or rejects each window
of challenges. We also state the guarantees a test should give: few false positives, few false negatives, and catching
an operator that frees memory only some of the time.
\item In Section~\ref{sec:general}, we first show that the auditor needs knowledge of honest answer times that does
not come from the operator (Theorem~\ref{thm:impossible}). When delays have known bounds, the
deadline test never rejects an honest operator and is optimal against the worst-case adversary (Theorem~\ref{thm:deadline}). Challenges at unpredictable times also catch an operator that frees memory
only some of the time (Theorem~\ref{thm:fresh}).
\item In Section~\ref{sec:memory}, we apply these results to memory challenges. For a single chain, we bound the chance
that the deadline test accepts an adversary with a given amount of missing data at each challenge (Theorem~\ref{thm:bounded}). We also explain why the chain's
latency law may fail on current hardware. For many chains with fan-out, as in VerificationArena, we give a similar bound
(Proposition~\ref{prop:throughput}). The
throughput bound has a limit: if the adversary can fetch missing data at, e.g., 1\% of the rate at which the honest operator
reads, the bound cannot certify missing shares below about 1\%, and longer challenges do not help
(Corollary~\ref{cor:floor}).
\item In Section~\ref{sec:link}, we analyse link exhaustion. We show that an adversary that keeps a large enough share of the buffer missing rarely passes, because its challenges are likely to read more missing data than the link can deliver
before the deadline (Proposition~\ref{prop:withheld}). This holds under three assumptions: (1) the accelerator cannot
answer without the stream crossing the link, (2) the auditor alone chooses which parts of the buffer challenges can read, and (3) every missing part that a challenge reads must be fetched over the link after the challenge is sent.
\item In Section~\ref{sec:measured}, we time simulated adversaries on an H100 server. Timed on the GPU, our tests
detected offloading of as little as 1\% of the data to host memory, and our program on the server's processors could not keep up with
the GPU on challenges with many parallel chains. Timed from another machine, detection was less reliable. An adversary
that recomputed cheaply computable data instead of reading it could sometimes fool our tests.
\item In Section~\ref{sec:related}, we compare with related work, and in Section~\ref{sec:sash}, we give open problems
and next steps.
\end{itemize}

\section{Resources and Checks}\label{sec:model}

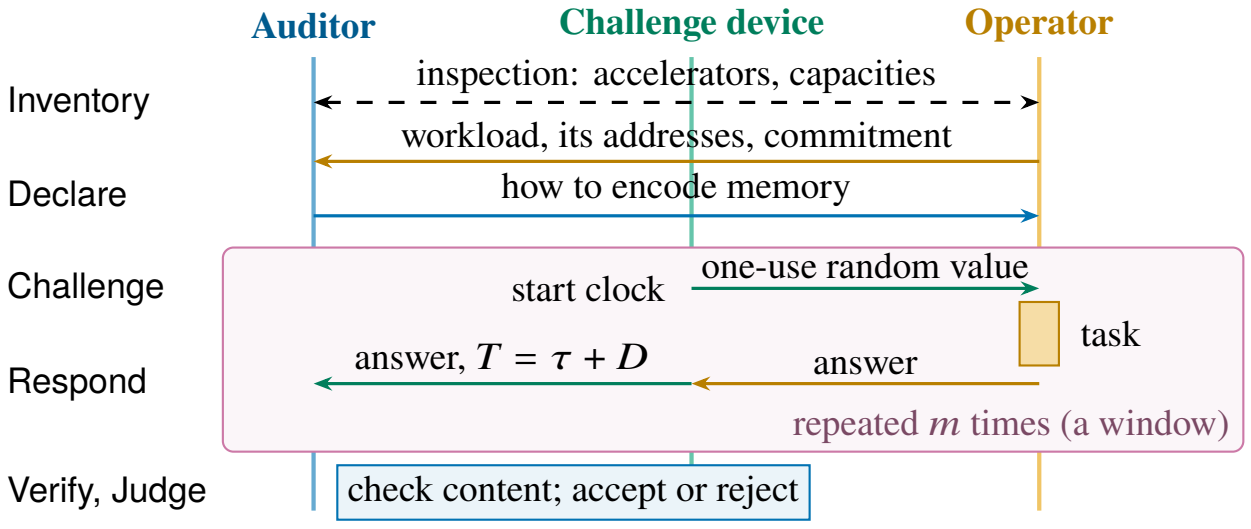
\begin{figure}[t]
\centering
\begin{tikzpicture}[x=1cm,y=0.30cm,font=\scriptsize,
  msg/.style={-{Stealth[length=3.5pt]},semithick},
  ph/.style={font=\scriptsize\sffamily,anchor=west},
  up/.style={above,inner sep=1.5pt}]
  \def\A{1.8}\def\C{4.3}\def\O{6.6}
  \foreach \x/\name/\col in {\A/Auditor/audC,\C/Challenge device/linkC,\O/Operator/opC}{
    \node[font=\scriptsize\bfseries,text=\col!80!black] at (\x,0.9) {\name};
    \draw[\col!60,thick] (\x,0.2) -- (\x,-9.8);
  }
  \node[ph] at (-0.35,-0.8) {Inventory};
  \draw[{Stealth[length=3.5pt]}-{Stealth[length=3.5pt]},semithick,dashed] (\A,-0.8) -- node[up] {inspection: accelerators, capacities} (\O,-0.8);
  \node[ph] at (-0.35,-2.8) {Declare};
  \draw[msg,opC!80!black] (\O,-2.1) -- node[up,text=black] {workload, its addresses, commitment} (\A,-2.1);
  \draw[msg,audC] (\A,-3.3) -- node[up,text=black] {how to encode memory} (\O,-3.3);
  \draw[rounded corners=2pt,draw=readC,fill=readC!7] (1.2,-4.0) rectangle (7.95,-8.5);
  \node[ph] at (-0.35,-4.9) {Challenge};
  \draw[msg,linkC!80!black] (\C,-4.9) -- node[up,text=black] {one-use random value} (\O,-4.9);
  \node[anchor=east] at (\C-0.05,-4.9) {start clock};
  \draw[draw=opC!80!black,fill=opC!35] (\O-0.13,-5.2) rectangle (\O+0.13,-6.6);
  \node[anchor=west] at (\O+0.15,-5.9) {task};
  \node[ph] at (-0.35,-7.0) {Respond};
  \draw[msg,opC!80!black] (\O,-7.0) -- node[up,text=black] {answer} (\C,-7.0);
  \draw[msg,linkC!80!black] (\C,-7.0) -- node[up,text=black] {answer, $T=\tau+D$} (\A,-7.0);
  \node[anchor=south east,fill=readC!7,inner sep=1pt,text=readC!60!black] at (7.9,-8.45) {repeated $m$ times (a window)};
  \node[ph] at (-0.35,-9.4) {Verify, Judge};
  \node[draw=audC,fill=audC!8,anchor=west,inner sep=2pt] at (\A+0.15,-9.4) {check content; accept or reject};
\end{tikzpicture}
\caption{The six phases of a timed memory challenge, for any instance (in the single chain of
\S\ref{sec:results} the task is a chain of reads). The auditor sees each answer's content and the time $T$ the
challenge device measures: processing time $\tau$ plus round-trip delay $D$ (\S\ref{sec:model}).}\label{fig:protocol}
\end{figure}
An accelerator gives its workload three resources: fast memory, which holds data; a link, which carries data into the
accelerator from the rest of the server; and processing time. This section models how an auditor can check the first
two with timed challenges; we leave processing time for later work (\S\ref{sec:sash}). We first introduce the parties,
the two resources and the challenges. We then define the central notion of the model, the cost law: a rule that gives
each representation that it covers a time floor, a lower bound on how long a correct answer from that representation
takes. Section~\ref{sec:accountant} defines the protocol
and the guarantees that a test should give.

\paragraph{Parties and inventory.} The \emph{operator} runs the datacenter. It is \emph{honest} if it follows the
protocol and keeps the declared state in its accelerators' fast memory; otherwise we call it an \emph{adversary}. The
\emph{auditor} sends unpredictable challenges from a challenge device that records when each answer arrives. The
device can be far away, nearby~\cite{petrie2026agenda}, or at the server's network link. An inspection gives a trusted
\emph{inventory}: the accelerators, the capacity of each memory tier, and an upper bound on compute rates. We take the
inventory as exact for memory. This is an idealisation, since error-correction cells, spare
regions~\cite{petrie2026agenda} and memory that the driver reserves make usable capacity differ from installed
capacity.

\paragraph{Threat model.} The adversary wants to run undeclared workloads, such as training a model in secret, on
accelerators that it has declared to be fully used. Such workloads need memory, link capacity and processing time; this
paper considers the first two. To obtain memory, the adversary can keep part of the declared state out of fast memory:
in a slower tier, compressed, or recomputed when needed. To obtain link capacity, it can use whatever part of the link
the auditor's data leaves free, for example to stream training data into the accelerator. The adversary owns all the
hardware and knows the protocol and the encoding, but not the auditor's randomness: the nonces and the challenge times.
Between challenges, it can change how it holds the state, based on all that it has seen: it is \emph{adaptive}.

The auditor tests each resource with a different \emph{check}. Reading memory
does not use it up, so a check of memory can only show what the memory holds at the moment the check runs. The link,
by contrast, carries a bounded number of bytes per second, and capacity spent on one transfer is not available for
another. A check of the link is therefore about how its capacity was used over an interval.

Ideally, the checks would show that the adversary is left with only a small \emph{slack} of memory and link capacity,
which limits the undeclared work that it can run. No check measures this slack directly. Instead, a check reads
certain pieces of data that should be in fast memory, including data that the auditor supplies, such as the stream that link
exhaustion writes into the buffer (\S\ref{sec:link}). Under its assumptions, it bounds the probability of passing an
operator that keeps at least a given number of these pieces entirely out of fast memory each time it is checked. Such
a bound is evidence against the operator only if it is small compared with the probability that an honest operator
passes. For the link, a bound on its use over an interval needs one more premise: an established lower bound on the
rate at which the auditor's data crosses the link (\S\ref{sec:memory}, \S\ref{sec:link}).

\paragraph{Memory.} The operator declares workloads whose state fills the fast memory $\fast$ (high-bandwidth memory, HBM) of each
accelerator. For each workload, it declares a \emph{declared region} of $\fast$ and the \emph{state} that should lie
there, such as a model's weights. Declared regions do not overlap and cover the fast memory of every inventoried
accelerator, and an honest answer only requires its accelerator's declared regions.\footnote{The checks below
are stated for one accelerator and its link to the host. A datacenter applies them to each inventoried accelerator,
for example to every GPU that holds part of a model's weights. Where accelerators share direct links, a neighbour's
memory is one more place where an adversary can hold data, and the analysis must then also bound how fast that
neighbour can serve it. Such a bound is left for future work (\S\ref{sec:link}, \S\ref{sec:measured}).} Whether and how
the operator runs the workload, and what else the processors do, need other evidence (\S\ref{sec:sash}).

\begin{figure}[t]
\centering
\begin{tikzpicture}[x=1cm,y=1cm,font=\scriptsize,
  box/.style={draw,rounded corners=2pt,semithick},
  ln/.style={draw=white,fill=stateC!75,minimum size=0.27cm,inner sep=0pt},
  fr/.style={draw=slowC,densely dashed,fill=slowC!8,minimum size=0.25cm,inner sep=0pt},
  rd/.style={draw=readC!85!black,very thick,fill=none,minimum size=0.29cm,inner sep=0pt}]
  \draw[box] (0,0) rectangle (3.75,2.2);
  \node[font=\scriptsize\bfseries] at (1.875,1.95) {Honest: tested part of $\fast$};
  \foreach \r in {0,...,3} \foreach \c in {0,...,9}
    \node[ln] at ({0.39+0.33*\c},{0.35+0.35*\r}) {};
  \begin{scope}[xshift=4.45cm]
  \draw[box] (0,0) rectangle (3.75,2.2);
  \node[font=\scriptsize\bfseries] at (1.875,1.95) {Adversary: tested part of $\fast$};
  \foreach \r in {0,...,3} \foreach \c in {0,...,9}{
    \pgfmathtruncatemacro{\freed}{(\r==0&&\c==2)||(\r==1&&\c==6)||(\r==2&&\c==1)||(\r==2&&\c==8)||(\r==3&&\c==4)||(\r==1&&\c==3)}
    \ifnum\freed=1 \node[fr] (c\r\c) at ({0.39+0.33*\c},{0.35+0.35*\r}) {};
    \else \node[ln] (c\r\c) at ({0.39+0.33*\c},{0.35+0.35*\r}) {}; \fi}
  \foreach \r/\c in {0/2,1/8,2/4,3/1} \node[rd] at ({0.39+0.33*\c},{0.35+0.35*\r}) {};
  \draw[box,fill=gray!10] (0.2,-1.35) rectangle (3.75,-0.6);
  \node[font=\scriptsize\bfseries,anchor=west] at (1.25,-0.8) {Host (main) memory};
  \foreach \c in {0,...,5} \node[ln,fill=slowC] at ({1.45+0.33*\c},-1.12) {};
  \draw[-{Stealth[length=3.5pt]},very thick,linkC] (1.05,-0.6) -- (1.05,0.19);
  \node[font=\tiny,anchor=east,align=right,text=linkC!70!black] at (0.98,-0.25) {link:\\[-1pt]fetch};
  \end{scope}
  \node[font=\tiny,align=left,anchor=north west] at (0,-0.25) {blue: lines of the declared state (encoded)\\[1pt]
    red, dashed: moved out; the space holds other work\\[1pt]
    red, in the host: the lines moved out\\[1pt] purple outline: lines that a challenge reads};
\end{tikzpicture}
\caption{Memory exhaustion (\S\ref{sec:model}). The declared state fills the tested part of the accelerator's fast
memory $\fast$ as $M$ lines, written in the auditor's encoding. The honest operator keeps every line there (left). An
adversary keeps some lines in the server's main memory (the host) and uses the freed space for other work (right). A
challenge reads lines at random addresses. Here the adversary fetches a missing line from the host over the link. The
cost law bounds how long a correct answer takes (Definition~\ref{def:instance}).}\label{fig:memory}
\end{figure}
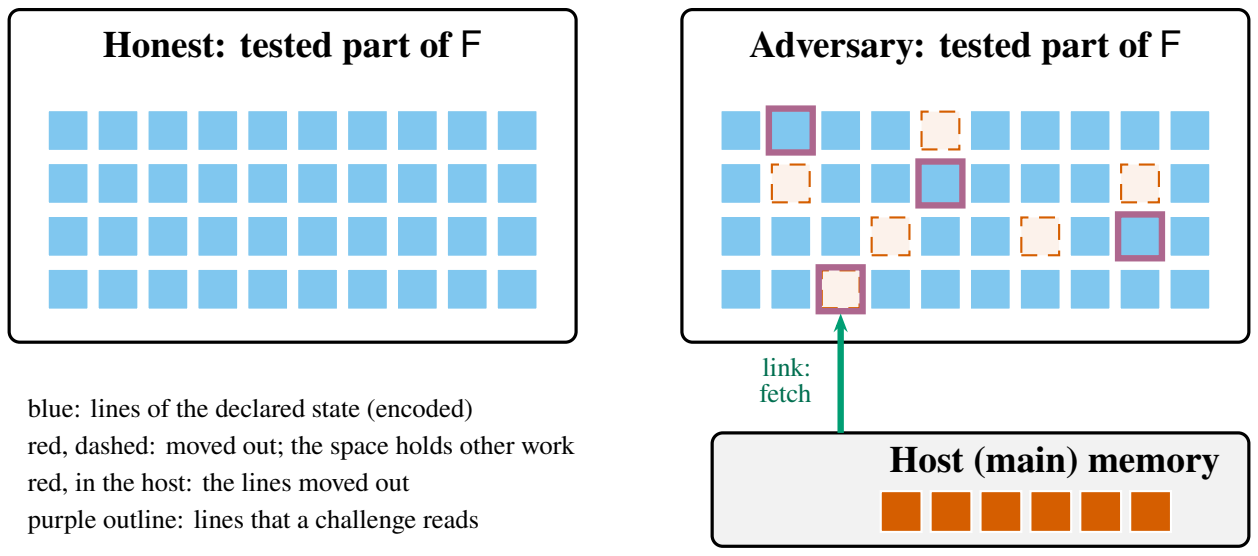
We view the part of $\fast$ that challenges read, $C$ bytes, as $M$ \emph{lines} $x_0,\dots,x_{M-1}$ of $b$ bytes each,
so $Mb=C$. The rest of $\fast$ is a declared \emph{scratch area} that the running workload rewrites and challenges do
not read. Since no challenge checks the scratch area, an adversary can use it for hidden work as well. The memory
available to an adversary is therefore the scratch area plus the bytes it frees. The lines are written in an \emph{encoding} that the auditor chooses, for example combined with pseudorandom
data, and a line's content before encoding is its \emph{plaintext}. The encoding can be the identity, as in the
memory-state challenge~\cite{petrie2026agenda}; then any extra time for serving compressed or regenerated content must
arise without its help. Like the scratch area, memory that the inventory misses is available to the adversary: if
the inventory misses up to $\eta C$ bytes, the bounds below still hold with these bytes added. An error in $M$, or in which lines a challenge can read, is different: the challenges
then test other memory than the auditor thinks.

\begin{figure}[t]
\centering
\begin{tikzpicture}[x=1cm,y=1cm,font=\scriptsize,
  box/.style={draw,rounded corners=2pt,semithick},
  pkt/.style={draw=linkC!70!black,fill=linkC!70,minimum width=0.16cm,minimum height=0.16cm,inner sep=0pt},
  rd/.style={-{Stealth[length=3pt]},densely dashed,semithick,readC!85!black}]
  \draw[box,fill=gray!10] (0,0) rectangle (2.05,2.6);
  \node[font=\scriptsize\bfseries,align=center] at (1.02,2.32) {Host};
  \node[align=center,font=\tiny] at (1.02,2.02) {(main processor\\[-1pt] and memory)};
  \draw[draw=linkC!70!black,fill=linkC!25] (0.18,0.95) rectangle (1.87,1.6);
  \node[align=center,font=\tiny] at (1.02,1.27) {stream data\\[-1pt]from the auditor};
  \draw[dashed,slowC,fill=slowC!8] (0.18,0.18) rectangle (1.87,0.75);
  \node[align=center,font=\tiny,text=slowC!70!black] at (1.02,0.46) {adversary's\\[-1pt]other work};
  \draw[fill=linkC!10,draw=linkC!70!black] (2.05,1.0) rectangle (4.25,1.55);
  \foreach \x in {2.3,2.65,3.0,3.35,3.7,4.05} \node[pkt] at (\x,1.27) {};
  \draw[-{Stealth[length=3.5pt]},semithick,linkC!80!black] (2.1,1.72) -- (4.2,1.72);
  \node[above,inner sep=1pt] at (3.15,1.72) {stream, $B_{\mathrm{str}}$ bytes/s};
  \draw[draw=slowC,dashed,fill=slowC!8] (2.05,0.42) rectangle (4.25,0.62);
  \draw[-{Stealth[length=3pt]},slowC] (2.1,0.52) -- (4.2,0.52);
  \node[below,inner sep=1.5pt,align=center,font=\tiny,text=slowC!70!black] at (3.15,0.42) {unchecked, $B-B_{\mathrm{str}}$};
  \node[font=\scriptsize\bfseries] at (3.15,2.32) {Link, $B$ bytes/s};
  \draw[box] (4.25,0) rectangle (8.35,2.6);
  \node[font=\scriptsize\bfseries] at (6.3,2.32) {Accelerator memory $\fast$};
  \def\cx{5.2}\def\cy{1.05}
  \foreach \i in {0,...,11}{
    \pgfmathsetmacro{\shade}{int(85-6*\i)}
    \fill[linkC!\shade] (\cx,\cy) ++({180-30*\i}:0.38) arc ({180-30*\i}:{150-30*\i}:0.38) -- ++({150-30*\i}:0.3)
      arc ({150-30*\i}:{180-30*\i}:0.68) -- cycle;
    \draw[white,thin] (\cx,\cy) ++({180-30*\i}:0.38) -- ++({180-30*\i}:0.3);
  }
  \draw[thin] (\cx,\cy) circle (0.38) (\cx,\cy) circle (0.68);
  \node[align=center,font=\tiny] at (\cx,\cy) {buffer};
  \node[font=\tiny,anchor=west] at (\cx+0.12,\cy+0.97) {newest};
  \draw[-{Stealth[length=2.5pt]},thin] (\cx+0.14,\cy+0.95) -- ({\cx+0.53*cos(165)},{\cy+0.53*sin(165)});
  \draw[-{Stealth[length=3.5pt]},semithick,linkC!80!black] (4.25,1.27) -- (\cx-0.66,1.2);
  \draw[draw=stateC!60!black,fill=stateC!45] (6.15,0.18) rectangle (8.18,1.6);
  \node[align=center,font=\tiny] at (7.16,0.95) {declared state\\[-1pt](encoded)};
  \draw[dashed,gray] (6.15,1.75) rectangle (8.18,2.08);
  \node[font=\tiny,text=gray!60!black] at (7.16,1.915) {scratch};
  \node[draw=readC!85!black,fill=readC!10,inner sep=1.5pt,font=\tiny] (ch) at (6.5,-0.45) {challenge (random time)};
  \draw[rd] ([xshift=-12pt]ch.north) -- (\cx+0.2,\cy-0.62);
  \draw[rd] ([xshift=-22pt]ch.north) -- (\cx-0.25,\cy-0.6);
  \draw[rd] ([xshift=6pt]ch.north) -- (6.75,0.18);
  \draw[rd] ([xshift=22pt]ch.north) -- (7.6,0.18);
  \node[font=\tiny,align=center] at (3.15,-0.45) {VerificationArena's rule: arrival signals must reach\\[-1pt]the auditor at minimum rates set by honest runs (\S\ref{sec:link})};
\end{tikzpicture}
\caption{Link exhaustion (\S\ref{sec:model}). The auditor's stream is meant to fill most of the link from the host
into the accelerator, at all times; for the honest operator it is written into a buffer in the accelerator's memory that keeps the most
recent part of the stream (shaded from newest to oldest). Challenges at random times read the declared state
and the buffer, so a correct answer depends on the prescribed contents of the buffer lines it reads. The rest of the link is unchecked; an
adversary could use it to bring in other work, through memory the challenges do not check.}\label{fig:link}
\end{figure}
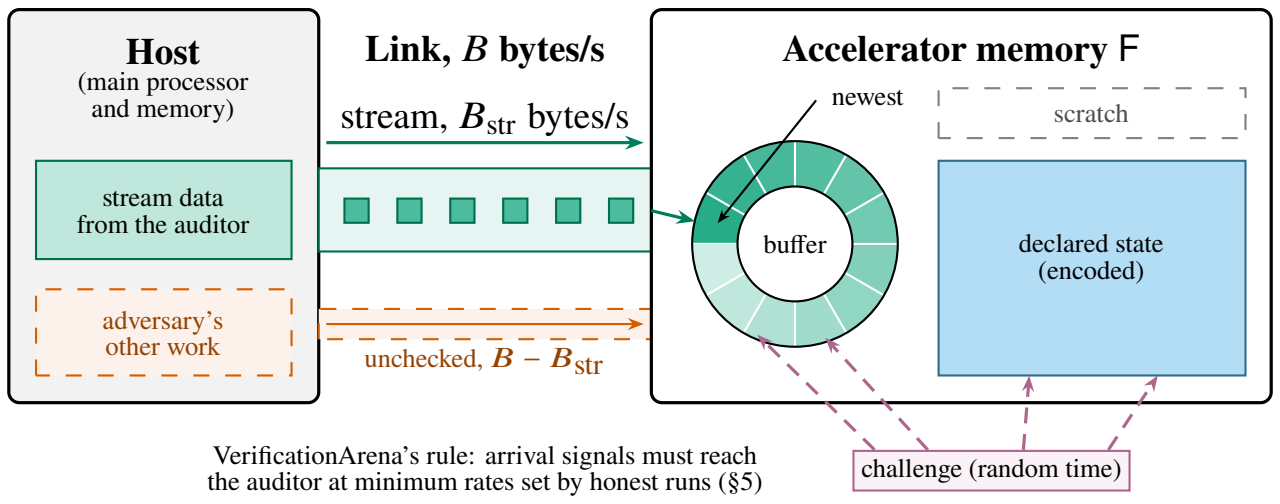
\paragraph{The link.} The second resource is the link that carries data into each accelerator from the server's main
processor and memory (the \emph{host}), at most $B$ bytes per second. An adversary could keep the data of hidden work in
host memory and bring it into the accelerator just in time for each computation, so that the work needs little
accelerator memory. Link exhaustion~\cite{sash2026arena} aims to occupy a prescribed share of the link. The auditor sends a
\emph{stream} of data at $B_{\mathrm{str}}\le B$ bytes per second, and the honest operator writes the stream, in order,
into a \emph{buffer}: a declared region of $\fast$ that holds the most recent part of the stream. The rest of the link,
$B-B_{\mathrm{str}}$, is the \emph{unchecked bandwidth}. Challenges also read the buffer, so the buffer is checked like
the rest of memory. VerificationArena adds a second test: the operator signals each piece of the stream that arrives, and the auditor
checks that these signals reach it at no less than a minimum rate. Figure~\ref{fig:link} shows the stream, the
buffer and both tests, which Section~\ref{sec:link} analyses.

For scale, an H200 has 141\,GB of fast memory, which it reads at up to 4.8\,TB/s~\cite{nvidia2026h200}. Its link to
the host, PCIe Gen5, is rated at 128\,GB/s in both directions together~\cite{nvidia2026h200}, so 64\,GB/s into the
accelerator~\cite{andersch2022hopper}, 75 times less than the memory's bandwidth. With lines of 128 bytes, as in
VerificationArena, this memory holds about $1.1\times10^9$ lines.

\paragraph{Challenges.} A \emph{challenge} is a fresh random value (a \emph{nonce}) and a task. The operator must
return a value computed from the nonce and the encoded state, and the honest operator computes it by reading lines of
its fast memory. A parameter $k$ sets the size of the task; for a chain of reads, $k$ is its length. The lines are
fixed while a challenge runs, so a challenge tests only state that does not change during it, such as model weights.
State that the workload keeps rewriting, such as the KV cache in which a language model keeps values computed from
earlier input, can be tested only if the tested version stays fixed during the challenge: the workload pauses, which costs it service time, or writes to a second copy, which costs it memory. The task and the honest code that computes it are public, and the
honest operator runs that code on its accelerator. The auditor cannot control which code, or which processor, computes
the answer. The operator knows the task in advance but not the nonce, nor when the challenge comes, and the auditor
checks only what comes back: a correct answer, and when it arrived.

\paragraph{Time.} An honest operator answers after processing time $\tau_H(k)$ ($H$ for honest). This time includes a
fixed overhead $c_0$ for starting the answer's code on the accelerator and for the server's software. An adversary can
\emph{shave} up to $s\le c_0$ off this time, for example with code that keeps running on the accelerator between
challenges, or with networking that bypasses the operating system. It can also \emph{pad}: answer later than it could.
Computing an answer ends at the \emph{handoff}, when the operator passes the answer on for sending; padding
holds it between the handoff and the send. Each challenge gets a single answer. The processing time runs from the nonce to the send, padding included, and the challenge
device observes $T=\tau+D$, where $\tau$ is the processing time and $D$ is the round-trip delay.
Figure~\ref{fig:protocol} shows these times within the phases of the protocol (\S\ref{sec:accountant}).

We assume that $\tau_H(k)$ is known exactly for every size $k$, and that $s$ does not grow with $k$. In practice,
$\tau_H(k)$ comes from calibration: timing honest answers on the inventoried hardware, for example on an idle
accelerator. An uncertainty about $\tau_H(k)$, given as an interval of width $U$, has the same effect as an uncertainty
of width $U$ about a constant part of the delay. For a latency law (below), it acts like extra shaving, $U+s$ in place
of $s$, which repetition does not remove.

\paragraph{Representations and the cost law.} The operator need not keep the lines in $\fast$. It can keep some in a
slower tier (\emph{offloading}), keep them compressed (\emph{compression}), or recompute them from other data
(\emph{regeneration}). A language model's KV cache, for example, can be recomputed from the input. Any such way of storing the lines, together with
what the operator does with them during a challenge until the handoff (for example copying lines back into $\fast$),
is a \emph{representation}. Padding is not part of it. Figure~\ref{fig:memory} shows the honest representation
and one that keeps some lines in host memory. A representation \emph{frees} the
bytes of $\fast$ that it leaves available for other work, such as hidden training, when a nonce is sent.

If a representation serves every challenge as fast as $\fast$ does, timing cannot expose an operator that uses it.
Each instance of the model therefore states, for each representation that it
covers, how long a correct answer must take at least:

\begin{definition}[Instance]\label{def:instance}
An \emph{instance} fixes four things:
\begin{itemize}
\item an encoding: how the lines are written;
\item a task: what a challenge asks, of size $k$;
\item the honest processing time $\tau_H(k)$;
\item a \emph{cost law}: a rule that gives a \emph{time floor} $\underline{\tau}_R\ge0$ to every representation $R$
that it covers. The floor depends on $R$ and on the challenge, for example on the lines that it reads.
\end{itemize}
\end{definition}

\noindent The time floor $\underline{\tau}_R$ is counted from the nonce: no correct answer from $R$ can be handed off
before it (Assumption~\ref{ass:cost}). The operator can be slower, but not faster.

Two examples show the two kinds of cost law that we use (\S\ref{sec:memory}). In the first, the reads come one after
another, as in a single chain of $k$ dependent reads (\S\ref{sec:results}). Suppose that the operator keeps some lines
in host memory until it hands off its answer. Such lines, and in general lines that the operator does not keep in
$\fast$ as the honest operator keeps them, are \emph{slow}. Suppose also that each distinct slow line that the chain
reads costs a fixed extra time $\tslow$. If the chain reads three of them, no correct answer takes less than
$\underline{\tau}_R=\tau_H(k)+3\tslow-s$: the honest time, plus $\tslow$ for each of these lines, less what the operator
can shave. In the second example, many reads run in parallel, as in many chains at once (\S\ref{sec:parallel}). The
extra times can then overlap, so the floor counts lines instead. Suppose that a challenge reads $V$ distinct lines that
are not in $\fast$ when the nonce is sent, and that every correct answer must bring them in while it is processed, at
no more than $\rho$ lines per second. Then no correct answer takes less than $\underline{\tau}_R=V/\rho$. We call the
first kind a \emph{latency law}, which charges extra time on dependent steps, and the second a \emph{throughput law},
which charges the time to deliver missing data.

Every instance must satisfy the first two assumptions below, which are enough to bound how often an adversary passes.
The third is needed only for lower bounds: it lets us show that some adversary does pass that often, so that the bound
cannot be improved.

\begin{assumption}[Valid floors]\label{ass:cost}
The representation is fixed before a challenge's nonce is sent, and the cost law covers it. Every
correct answer from $R$ is handed off at least $\underline{\tau}_R$ after the nonce.
\end{assumption}

\begin{assumption}[Fresh challenges]\label{ass:fresh}
Consider the whole history before the nonce is sent: earlier challenges, their answers and arrival times, the
operator's earlier and current representations, and what the auditor has already fixed for this challenge (for the
link, which lines it may read, \S\ref{sec:link}). Given this history, the nonce and the challenge's own randomness have a
fixed distribution, independent of the history.
\end{assumption}

\begin{assumption}[Attaining the floor, lower bounds only]\label{ass:wait}
A representation $R$ \emph{attains its floor} if, at every challenge, the operator using it can send a
correct answer at any processing time of at least $\underline{\tau}_R$, the least that the cost law allows.
\end{assumption}

\noindent Each result that uses Assumption~\ref{ass:wait} names the representations that must attain their floor.

Establishing the cost law is the hard part of any instance. The floor must hold on the real hardware for every way of
answering that the operator has, including computing the answer on another processor. A floor of $0$ is always valid
but proves nothing. For the deadline test (\S\ref{sec:general}), a cost law helps only if the floors of representations
that free memory are likely to exceed the largest processing time that the test accepts, and floors of at most
$\tau_H(k)$ cannot show detection. A cost law also says nothing about the representations that it does not cover: the
single chain's law, for example, does not cover copying lines back during a challenge (\S\ref{sec:results}), while the
law for many chains does. Data that the operator prepares for possible challenges counts as part of its
representation.

\paragraph{Timing models.} A \emph{delay schedule} gives the delay $D_i$ of each challenge $i$. A timing model says
which schedules can occur: the \emph{admissible} ones. The main text uses the \emph{$\Delta$-bounded} model, in which
$D\in[d,d+\Delta]$ with $d$ and $\Delta$ known, and the adversary chooses the delays within this interval.
Appendix~\ref{app:stoch} treats random delay, in which each delay is a fixed offset plus a random \emph{jitter}.

In the $\Delta$-bounded model, $\tau_H(k)$ is the greatest lower bound on the time in which an honest operator computes
its answer on the inventoried hardware, under any condition that the operator can create, for example an idle
accelerator. Other ways of answering can be faster by up to $s$. When an honest answer takes longer, the extra time
counts as delay: with processing time $t$ and network delay $D_{\mathrm{net}}$, its effective delay is
$D_{\mathrm{net}}+(t-\tau_H(k))$. So $d$ bounds the network delay of every answer from below, and $d+\Delta$ bounds the
effective delay of every honest answer from above. $\Delta$ must therefore cover the variation of honest answer times,
from launch, scheduling, clocks, the addresses read and other work on the device, and can grow with $k$
(Appendix~\ref{app:chain}).

\subsection{The Protocol and Its Guarantees}\label{sec:accountant}

The protocol turns challenges and answer times into verdicts. This subsection describes its phases and the three
properties that we ask of it.

\paragraph{Interface.} The protocol has the six phases of Figure~\ref{fig:protocol}. In the phase \textsf{Judge}, the
auditor gives one verdict, accept or reject, on each \emph{window}: a batch of $m$ consecutive challenges, judged from
the verified content and the observed times. A window can be a single challenge ($m=1$). With the deadline test of
\S\ref{sec:general}, an adversary must meet every deadline in the window, so a longer window never makes passing
easier. Protocols differ only in the rule by which \textsf{Judge} gives its verdict. We call this rule a \emph{test},
and a test has the properties below when its protocol has them. The auditor's random choices set the challenges and
when each is sent; the answers and their times enter only \textsf{Verify} and \textsf{Judge}.

We take \textsf{Verify} to be ideal: it checks every answer and rejects any answer whose content is wrong. We do not
build such a check. One way to build it is \emph{replay}: the declaration names the
model and the inputs that produce the state, the inputs are recorded as they arrive, and the auditor reruns the model on
them deterministically, so that it holds the same state and can compute every correct answer itself. An
alternative~\cite{petrie2026agenda} checks only a sample of answers: each must follow from a committed snapshot of the state, which must be the declared workload's state, checked in zero knowledge (without revealing the state)~\cite{goldwasser1989knowledge} or by recomputation. Checking a
sample can miss a wrong answer; on proving inference, see~\cite{sun2024zkllm,berrang2026proving}. We also take each
challenge to have exactly one correct answer, given the declared state, as a chain does; the results do not cover tasks
with several. What remains is where a correct answer came from, and only its time can show this.

\begin{figure}[t]
\centering
\begin{tikzpicture}[x=1cm,y=1cm,font=\scriptsize,
  ch/.style={-{Stealth[length=3.5pt]},thick,audC}]
  \def\x{1.6}\def\w{0.5}
  \foreach \i in {1,4,6,7,10,12}{\fill[stateC!60] ({\x+\w*(\i-1)},-0.2) rectangle ({\x+\w*\i},0.2);}
  \foreach \i in {2,3,5,8,9,11}{\fill[slowC!15] ({\x+\w*(\i-1)},-0.2) rectangle ({\x+\w*\i},0.2);}
  \foreach \a/\b in {2/3,5/5,8/9,11/11}{\draw[slowC,densely dashed,thick] ({\x+\w*(\a-1)},-0.2) rectangle ({\x+\w*\b},0.2);}
  \foreach \i in {0,...,12}{\draw[gray!70] ({\x+\w*\i},-0.2) -- ({\x+\w*\i},-0.32);}
  \draw[decorate,decoration={brace,mirror,amplitude=2.5pt},gray!70!black]
    ({\x+\w*0},-0.36) -- ({\x+\w*1},-0.36) node[midway,below=2pt,font=\tiny,text=black] {one slot};
  \node[anchor=east,font=\tiny,align=right] at ({\x-0.05},0) {operator's\\[-1pt]memory};
  \foreach \t in {1.3,4.6,6.2,9.7}{\draw[ch] ({\x+\w*\t},0.75) -- ({\x+\w*\t},0.2);}
  \node[anchor=east,font=\tiny,align=right,text=audC] at ({\x-0.05},0.6) {auditor's\\[-1pt]challenges};
  \node[font=\tiny,text=slowC!80!black,anchor=south] (cap) at ({\x+\w*3.2},1.05) {freeing memory and challenged: rejected w.p.\ $\ge p_{\mathrm{rej}}$};
  \foreach \t in {1.3,4.6}{\draw[slowC!70!black,thin,densely dotted] ({\x+\w*\t},0.75) -- (cap.south -| {\x+\w*\t},0);}
  \node[font=\tiny,text=slowC!80!black,anchor=north,align=center] at ({\x+\w*8},-0.36) {freeing memory,\\[-1pt]not challenged};
  \fill[stateC!60] (2.3,-1.05) rectangle (2.58,-0.87); \node[anchor=west,font=\tiny] at (2.58,-0.96) {honest};
  \fill[slowC!15] (3.4,-1.05) rectangle (3.68,-0.87); \draw[slowC,densely dashed,thick] (3.4,-1.05) rectangle (3.68,-0.87);
  \node[anchor=west,font=\tiny] at (3.68,-0.96) {frees memory};
  \draw[->,gray] (\x,-1.35) -- ({\x+\w*12+0.15},-1.35) node[right,font=\tiny,text=black] {time};
\end{tikzpicture}
\caption{Slots (\S\ref{sec:accountant}): why challenges must come at unpredictable times. Time is cut into short slots.
At the start of each slot, the operator chooses its representation for the slot; here, it is honest or frees more than $\varphi$ bytes (dashed).
In each slot, the auditor sends a challenge with probability $p_{\mathrm{chal}}$ (arrows), and the operator cannot
predict which slots get one. Here most slots get none: they are the time between challenges, in which an adversary would
use the memory it frees. Freeing memory in a slot that gets no challenge goes unseen; in a slot that gets one, it
leads to rejection with probability at least $p_{\mathrm{rej}}$. So freeing memory in $h$ slots and never being
rejected has probability at most $(1-p_{\mathrm{chal}}p_{\mathrm{rej}})^h$ (Theorem~\ref{thm:fresh}).}\label{fig:slots}
\end{figure}
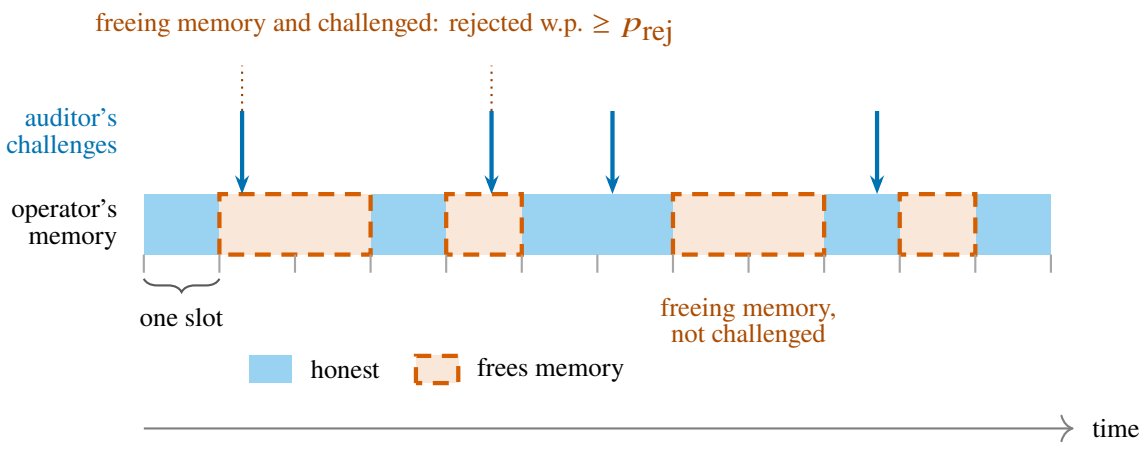
\paragraph{Properties.} We ask the protocol for three properties. The first two bound the two errors that a test can
make. An honest operator should rarely be rejected, that is, the test should have few false positives (\emph{timing
completeness}). An operator that obeys the instance's cost law at every challenge and keeps more than a given amount of
memory free at every challenge of a window should rarely be accepted, that is, the test should have few false negatives
(\emph{residency soundness}). The third property covers an operator that frees memory only some of the time: it should
rarely free more than that amount many times and never be caught (\emph{freshness}). Before stating them precisely
(Definition~\ref{def:props}), we fix the terms that they use.

Fix a timing model. Probabilities are over the random choices of the auditor and of the operator, the nonces, the
challenges' own randomness (for a chain, its addresses) and, under random delay, the jitter. An operator
\emph{deviates} at a challenge if its representation frees more than $\varphi$ bytes when the nonce is sent.

Freshness alone uses \emph{slots}, short periods of time, for example a fraction of a second.
At the start of each slot, the operator fixes its representation for the slot. Then the auditor challenges in that
slot with probability $\pchal{}$, independently of everything before. Slots thus say when challenges are sent: when
$\pchal{}$ is small, most slots have no challenge, and they are the time between challenges. Whether a slot leads to
rejection is settled by the end of the slot, for example when its challenge is judged as a window of one challenge
($m=1$) by the deadline test. An operator is never rejected over a horizon of slots if none of them leads to rejection. Figure~\ref{fig:slots} shows challenges landing in some, but not all, of the slots in which an adversary frees memory.

\begin{definition}[Properties of a protocol]\label{def:props}
\leavevmode
\begin{itemize}
\item \textbf{Timing completeness ($\alpha$).} For every admissible schedule, an honest operator is rejected in a window with
probability at most $\alpha$. An honest operator keeps the declared state in $\fast$ and answers in time $\tau_H(k)$.
\item \textbf{Residency soundness ($\varphi,\beta$).} Consider every operator that deviates at every challenge of the window
and obeys the instance's cost law. For every such operator and every admissible schedule, the probability of
acceptance is at most $\beta$.
\item \textbf{Freshness ($\varphi,h,\bfresh$).} Over a horizon of slots, for every adaptive operator that obeys the
instance's cost law in the slots where it frees more than $\varphi$ bytes, and for every admissible schedule, the
probability that it is never rejected \emph{and} its representation frees more than $\varphi$ bytes in at least $h$
slots is at most $\bfresh$.
\end{itemize}
\end{definition}

Residency soundness bounds the probability that a whole window passes while the operator deviates throughout it. It is
not a certificate for a single answer. Under random delay (Appendix~\ref{app:stoch}), the three properties are defined
with the distribution of the jitter in place of ``for every admissible schedule''.

\paragraph{Attacks.} Table~\ref{tab:attacks} lists the ways of faking ``full'' that we consider, and their status in
the model. An attack can be cheating that a property bounds, a capability that the model grants the operator,
something that an assumption excludes, or something outside the model.

\begin{table}[t]
\centering\footnotesize
\begin{tabularx}{\columnwidth}{@{}>{\raggedright\arraybackslash}p{0.33\columnwidth}>{\raggedright\arraybackslash}X@{}}
\toprule
Attack & Status in the model\\
\midrule
Offloading to host memory, a solid-state drive or another GPU & Cheating that residency soundness bounds if the cost law gives it a large enough floor (for the single chain, Thms~\ref{thm:bounded},~\ref{thm:stoch}, where the extra time per slow line is at most the tier's extra time on the chain's path)\\
Compression; regeneration (KV cache from its input; exclusive-or (XOR) with known plaintext, e.g.\ the same weights on several accelerators; XOR overlay, App.~\ref{app:encoding}) & Bounded only if the cost law gives it a large enough floor; for the single chain, a small extra time per line weakens the bounds (Prop.~\ref{prop:regen})\\
Serving the task on another processor (host CPU) & For the single chain, violates its cost law (Assumption~\ref{ass:penalty}, \S\ref{sec:results}) if its complete path answers sooner than the minimum processing time that law requires; outside the guarantee\\
Shaving the honest path; padding answers & Capabilities granted ($s$; Theorem~\ref{thm:impossible}); a speed-up per step is excluded (\S\ref{sec:model})\\
Time-sharing (freeing memory between challenges) & Cheating that freshness bounds (Theorem~\ref{thm:fresh}, with a deadline on each answer)\\
Restoring lines during a challenge & Outside the cost laws for one chain (Assumptions~\ref{ass:penalty} and~\ref{ass:fanout}, \S\ref{sec:results}, \S\ref{sec:parallel}); covered by the law for many chains and the buffer (Assumption~\ref{ass:throughput}, \S\ref{sec:parallel}, \S\ref{sec:link})\\
Tailoring the layout to the challenge; answers prepared in advance & Choosing the layout at the nonce from the nonce itself is excluded (Assumption~\ref{ass:fresh}); restoring lines to $\fast$ after the nonce and before the handoff is part of the representation, not covered by Assumptions~\ref{ass:penalty} and~\ref{ass:fanout}, which fix the slow lines until the handoff, but covered by Assumption~\ref{ass:throughput}; data prepared for possible challenges is part of the representation, bounded only through the cost law\\
Undeclared accelerators & Excluded by the requirement that every inventoried accelerator's memory be declared; how a declared accelerator's compute is used is outside the memory guarantee\\
Relocation to an equally fast accelerator; capacity not in the inventory (e.g.\ error-correction cells, spare regions~\cite{petrie2026agenda}) & Outside the model; at most $\eta C$ untested usable bytes add $\eta C$ to the bound on bytes freed\\
Work that needs little extra memory & Can leave memory evidence unchanged; needs evidence of what the accelerators compute\\
\bottomrule
\end{tabularx}
\caption{Ways of faking ``full'' and their status in the model.}\label{tab:attacks}
\end{table}

\section{General Results}\label{sec:general}

This section gives five results that hold for every instance. We first show that timing needs independent knowledge
of honest answer times (Theorem~\ref{thm:impossible}). We then give a deadline test that no test without false
positives beats, in the worst case over adversaries and delays (Theorem~\ref{thm:deadline}), and show how unpredictable
challenges catch an operator that cheats only some of the time (Theorem~\ref{thm:fresh}). Two lemmas say what a check
of the link leaves to the operator (Lemma~\ref{lem:conservation}) and how tests combine (Lemma~\ref{lem:combine}).
Proofs are in Appendix~\ref{app:proofs}.

\paragraph{Impossibility.} The auditor sees only the answers and when they arrive. Suppose that it cannot rule out a
constant extra delay $w$ on the whole path: some list of delays $D^\ast$ can occur, and so can the same list with every
delay longer by $w$, written $D^\ast+w$. This happens, for example, when the auditor knows a constant part of the delay
only to within $w$, or under the version of partial synchrony in which delays are bounded but the bound is not
known~\cite{dwork1988consensus}. An operator that has a correct answer within $\tau_H(k)+w$ can then \emph{wait}: send
it so that it arrives when an honest answer would under $D^\ast+w$. The auditor cannot tell the two cases apart:

\begin{theorem}[Impossibility]\label{thm:impossible}
Suppose that timing completeness is required for every admissible schedule, as in the $\Delta$-bounded model, and
that, for some $w\ge0$, a schedule $D^\ast$ and the schedule $D^\ast+w$, with every delay longer by $w$, are both
admissible. Let
$\mathcal{E}$ be the event that an operator facing $D^\ast$ has a correct answer ready (handed off) within
$\tau_H(k)+w$ of the nonce at every challenge of the window.
\begin{enumerate}[label=(\alph*),leftmargin=*,nosep]
\item The operator can send its answers so that every test with timing completeness $\alpha$ accepts it under
$D^\ast$ with probability at least $\Prob[\mathcal{E}]-\alpha$.
\item So, if $\mathcal{E}$ always holds for an operator that frees more than $\varphi$ bytes at every challenge and obeys
the cost law, it can send its answers so that every test with timing completeness $\alpha$ accepts it under $D^\ast$ with
probability at least $1-\alpha$: no test has residency soundness at $\varphi$ with $\alpha+\beta<1$.
\end{enumerate}
\end{theorem}

\noindent This holds even against an adaptive operator. The auditor therefore needs knowledge of honest arrival times
that does not come from the operator's answers, such as a bound on how late they can be, or a calibrated distribution.
An operator whose representation attains its floor (Assumption~\ref{ass:wait}) can make $\mathcal{E}$ hold whenever
the floor is at most $\tau_H(k)+w$ at every challenge; \S\ref{sec:results} gives this probability for the single
chain.

\paragraph{The deadline test.} In the $\Delta$-bounded model, an honest answer arrives by $\tau_H(k)+d+\Delta$. The
deadline test rejects a window (\S\ref{sec:accountant}) if any of its answers arrives later. Since no delay is below
$d$, the test accepts only processing times up to $\tau^\star=\tau_H(k)+\Delta$. Write $\underline{\tau}^{(i)}$ for the
floor of the operator's representation at challenge~$i$ (Assumption~\ref{ass:cost}); the test accepts an operator only
if $\underline{\tau}^{(i)}\le\tau^\star$ at every challenge.

\begin{theorem}[Deadline test]\label{thm:deadline}
In the $\Delta$-bounded model:
\begin{enumerate}[label=(\alph*),leftmargin=*,nosep]
\item The deadline test never rejects an honest operator ($\alpha=0$). If, given the history before each nonce,
$\Prob[\underline{\tau}^{(i)}\le\tau^\star]\le a$, the test accepts the operator with probability at most $a^m$, under
every admissible schedule, even if the operator adapts.
\item If the deadline test accepts an operator with probability $\beta_0$ under an admissible schedule $D$, then, by
only delaying its answers, the operator can make every test with timing completeness $\alpha$ accept it under $D$
with probability at least $\beta_0-\alpha$.
\item If a representation answers every challenge correctly and attains its floor (Assumption~\ref{ass:wait}), an
operator using it can send its answers so that every test with timing completeness $\alpha$ accepts it when
every delay is $d$ ($D\equiv d$) with probability at least $\Prob[\underline{\tau}^{(i)}\le\tau^\star\text{ for all }i\le m]-\alpha$.
\end{enumerate}
\end{theorem}

\noindent Part (b) makes the deadline test optimal: no test that never rejects an honest operator does better, in the
worst case over schedules and adversaries, because a copy of the adversary that only delays its answers frees the same
memory and passes the other test at least as often. Part (b) does not need Assumption~\ref{ass:wait}, since every
operator can pad. Sections~\ref{sec:memory} and~\ref{sec:link} bound $a$ for each check. Part (c) gives a lower bound
for an adversary whose representation attains its floor; for a test that never rejects an honest operator
($\alpha=0$), it equals the bound of (a) when, given the history, each floor is at most $\tau^\star$ with probability
exactly $a$.

The width $\Delta$ of the delay range is therefore time that an adversary can spend without any test noticing; under a
latency law, it can spend an extra time of up to $\Delta+s$. Only the width matters: a constant propagation delay adds
to $d$, not to $\Delta$. If an adversary's answer can be ready within $\tau_H(k)+\Delta$, it can arrive when an honest
answer delayed by $d+\Delta$ would. A cleverer test cannot catch more; only a smaller $\Delta$, or larger floors for
adversaries, can. To give residency soundness at $\varphi$, an instance must also relate the bytes freed to the event
that $a$ bounds.

\paragraph{Part-time cheating.} A check of memory shows only what the memory holds when it runs, so an operator could
free memory only some of the time. With the slots of \S\ref{sec:accountant}, a slot is \emph{deviating} if the
representation fixed for it frees more than $\varphi$ bytes. For the buffer, \S\ref{sec:link} uses another property of
the representation in the same role.

\begin{theorem}[Freshness]\label{thm:fresh}
Suppose that whether a slot leads to rejection is settled by the end of the slot, and that, after every history, a
challenge in a deviating slot leads to rejection with probability at least $\prej{}$. Then, for every adaptive
operator and every $h\ge1$, the probability that it is never rejected \emph{and} has at least $h$ deviating slots is at
most $(1-\pchal\prej{})^h\le e^{-\pchal\prej h}$.
\end{theorem}

\noindent This holds for every instance and timing model. If $0<\bfresh<1$, $\prej>0$ and $\ln(1/\bfresh)\le \prej h$,
the challenge rate $\pchal{}=\ln(1/\bfresh)/(\prej h)$ keeps the probability at most $\bfresh$. Each instance supplies
$\prej$. For the deadline test with one challenge per slot, Theorem~\ref{thm:deadline}(a) with $m=1$ gives
$\prej\ge1-a$; \S\ref{sec:results} and \S\ref{sec:link} give $a$. We assume, and do not derive, that a representation
stays fixed for a slot. With a test that has false positives, ``never rejected'' would also need completeness over the
horizon.

\paragraph{Conservation on the link.} The auditor sends the stream of link exhaustion at $B_{\mathrm{str}}$ of the
link's $B$ bytes per second; the rest is the unchecked bandwidth (\S\ref{sec:model}). Bytes of the stream that do not
cross the link are \emph{withheld}.

\begin{lemma}[Conservation]\label{lem:conservation}
If, over a period, a share $\omega$ of the stream's bytes is withheld, the operator's own inbound traffic over the
period averages at most $B-(1-\omega)B_{\mathrm{str}}$ bytes per second: the unchecked bandwidth plus
$\omega B_{\mathrm{str}}$.
\end{lemma}

\noindent In other words, an operator that uses more of the link than the unchecked bandwidth, on average, must
withhold part of the stream. The lemma speaks only of averages over the period, and it needs an established bound on
how much of the stream crossed the link (\S\ref{sec:link}).

\paragraph{Combining tests.} In the phase \textsf{Judge}, the auditor can apply several tests to the same window:
nothing more is sent, and each test gives its own verdict on what the auditor observed. The window is accepted only if
every test accepts it. VerificationArena, for example, judges the answer times with a tail rule (at most one answer
above a calibrated threshold) and a trimmed-mean rule, and separately judges the rate at which the operator signals
that the stream has arrived, against a minimum rate (\S\ref{sec:link}):

\begin{lemma}[Combining tests]\label{lem:combine}
Let a window be accepted exactly when each of $r$ tests accepts, each a function of what the auditor observes. If test
$j$ rejects an honest operator with probability at most $\alpha_j$, the window does so with probability at most
$\sum_j\alpha_j$. If, with all $r$ tests running, some test accepts a given operator with probability at most $\beta$,
so does the window.
\end{lemma}

\noindent The bounds on false positives thus add up across tests, while a bound on adversaries from one test carries
over to the window only for the operators that this test covers.

\section{Memory Exhaustion}\label{sec:memory}

The results of \S\ref{sec:general} hold for every instance. This section analyses one family of challenges, chains of reads, and
shows where the two kinds of cost law of \S\ref{sec:model} come from. A single chain of dependent reads suggests a
latency law (\S\ref{sec:results}). When many chains run in parallel, their waits can overlap, so we assume a latency law
only for one chain and use a throughput law for many (\S\ref{sec:parallel}); this law bounds the total time of an
answer, not its extra time. Both kinds rest on the encoding, which must make missing lines costly to rebuild
(\S\ref{sec:encoding}). Other tasks fit the same framework but need their own cost law, stated and justified for that
task. A new challenge can reuse either analysis if it meets its assumptions, both on which lines it reads and on its
cost, and if two laws hold for the same challenge, the larger of their floors is also a floor. Proofs are in
Appendix~\ref{app:proofs}.

\subsection{Latency Laws: the Single Chain}\label{sec:results}

\paragraph{Latency laws.} A latency law gives every representation $R$ that it covers a floor
$\underline{\tau}_R=\tau_H(k)+\Pi_R-s$, with $\Pi_R\ge0$, the \emph{penalty} of $R$: a lower bound on its extra time
before shaving.

\paragraph{The single chain.} To show how the framework of \S\ref{sec:model}--\S\ref{sec:general} applies to a
concrete challenge, we start with the challenge of SASH's concept note~\cite{sash2026memexh}, which is also the simplest latency
challenge. The note's proposal works as follows. Every memory write is combined, by
bitwise exclusive-or (XOR), with pseudorandom data generated from a short seed that the auditor chooses, to make the
state incompressible. At random times, the operator must run a chain: alternate hashing and memory reads, each hash
giving the address of the next read. The auditor checks the result in zero knowledge. The proposal also asks for a hash
that only the target GPU model can compute efficiently. It does not specify one, and our instance leaves the hash
generic.

\begin{figure}[t]
\centering
\begin{tikzpicture}[x=1cm,y=1cm,font=\scriptsize,
  ln/.style={draw=white,fill=stateC!75,minimum width=0.46cm,minimum height=0.4cm,inner sep=0pt},
  sl/.style={draw=slowC,densely dashed,thick,fill=slowC!10,minimum width=0.46cm,minimum height=0.4cm,inner sep=0pt},
  hop/.style={-{Stealth[length=3.5pt]},semithick,readC!85!black},
  seg/.style={draw,minimum height=0.32cm,inner sep=0pt,anchor=west}]
  \node[font=\scriptsize\bfseries,anchor=west] at (0.55,2.35) {Tested part of $\fast$ ($M$ lines)};
  \foreach \i in {0,...,13}{
    \ifnum\i=8 \node[sl] (m\i) at ({0.85+0.52*\i},1.25) {};
    \else \node[ln] (m\i) at ({0.85+0.52*\i},1.25) {}; \fi}
  \node[font=\tiny,below=1pt,text=slowC!80!black] at (m8.south) {slow};
  \node[draw=readC!85!black,fill=readC!10,inner sep=1.5pt,font=\tiny] (n) at (0.0,1.25) {nonce};
  \draw[hop] (n.north) to[out=60,in=120] node[pos=0.5,above,font=\tiny,inner sep=1pt] {1} (m2.north);
  \draw[hop] (m2.north) to[out=60,in=120] node[pos=0.5,above,font=\tiny,inner sep=1pt] {2} (m5.north);
  \draw[hop] (m5.north) to[out=60,in=120] node[pos=0.5,above,font=\tiny,inner sep=1pt] {3} (m8.north);
  \draw[hop] (m8.north) to[out=60,in=120] node[pos=0.5,above,font=\tiny,inner sep=1pt] {4} (m12.north);
  \draw[hop] (m12.south) to[out=-90,in=180] ({0.85+0.52*12+0.45},0.55) node[right,font=\tiny,inner sep=1pt] {answer};
  \def\u{0.85}
  \node[anchor=east,font=\tiny] at (1.0,-0.2) {honest};
  \node[seg,fill=gray!15,minimum width=0.7cm] at (1.05,-0.2) {$c_0$};
  \foreach \j in {0,...,3} \node[seg,fill=stateC!55,minimum width=\u cm] at ({1.75+\u*\j},-0.2) {$t_0$};
  \draw[{Stealth[length=3pt]}-{Stealth[length=3pt]}] (1.05,-0.52) -- ({1.75+4*\u},-0.52) node[midway,below,font=\tiny] {$\tau_H(k)=c_0+kt_0$};
  \node[anchor=east,font=\tiny] at (1.0,-1.25) {adversary, floor};
  \node[seg,fill=gray!15,minimum width=0.7cm] at (1.05,-1.25) {$c_0$};
  \node[seg,fill=stateC!55,minimum width=\u cm] at (1.75,-1.25) {$t_0$};
  \node[seg,fill=stateC!55,minimum width=\u cm] at ({1.75+\u},-1.25) {$t_0$};
  \node[seg,fill=stateC!55,minimum width=\u cm] at ({1.75+2*\u},-1.25) {$t_0$};
  \node[seg,draw=slowC,fill=slowC!25,densely dashed,minimum width=1.2cm] at ({1.75+3*\u},-1.25) {$\tslow$};
  \node[seg,fill=stateC!55,minimum width=\u cm] at ({1.75+3*\u+1.2},-1.25) {$t_0$};
  \node[anchor=west,font=\tiny,align=left] at ({1.8+4*\u+1.2},-1.25) {step 3 reads\\[-1pt]the slow line};
\end{tikzpicture}
\caption{The single chain (\S\ref{sec:results}), with $k=4$ steps. The first address comes from the nonce; each later
address depends on the line just read, so the chain cannot run ahead. The answer is a hash of the last line. A
\emph{slow} line is one that the adversary does not keep in $\fast$ as the honest operator does; here step~3 reads one.
Below: the honest processing time $\tau_H(k)=c_0+kt_0$, where $t_0$ is the time of one read and hash; and the
adversary's time floor under the chain's cost law, a lower bound drawn with no shaving ($s=0$): longer by $\tslow$ for
each distinct slow line that the chain reads (Assumption~\ref{ass:penalty}).}\label{fig:chain}
\end{figure}
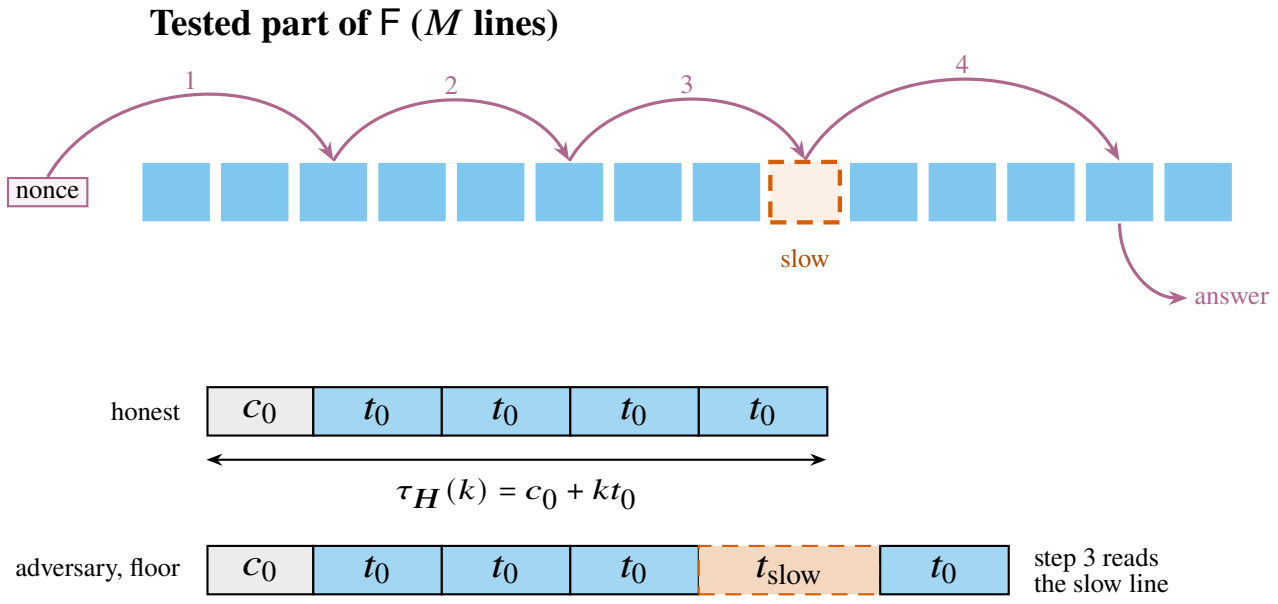
In our instance, the encoding is XOR with the seeded data, and the task is a chain of $k$ steps. Figure~\ref{fig:chain}
shows a chain of four steps that reads one slow line, and the time this line adds to the floor. Step $j$ reads the line at address $a_j$. The first address $a_1$ is derived from the nonce,
and $a_{j+1}$ is a hash of the nonce, $j$ and the line just read. The chain returns a hash of the last line. Each read
samples a line from the tested part of $\fast$ on the challenged accelerator. The honest time is
$\tau_H(k)=c_0+kt_0$, where $t_0$ is the time of one step: a read, which takes $t_{\mathrm{read}}$, and a hash. The
reads cannot overlap, so the time is set by the hash and by the latency of each read.

Assumptions~1C--3C state Assumptions~\ref{ass:cost}--\ref{ass:wait} for the chain. 1C and 2C are slightly stronger,
and 3C names a representation that attains its floor for each number of slow lines. The cost law also relates the
bytes freed to the slow lines:

\begin{chainassumption}{1C}[Latency law for the chain]\label{ass:penalty}
The representation, fixed as in Assumption~\ref{ass:cost}, determines the set $S$ of its slow lines, which stays the
same until the answer is handed off. Any correct answer is handed off at least $\tau_H(k)+\tslow{} V-s$ after the nonce, where $V$ is the number of distinct slow lines that the chain visits, $\tslow>0$ is the extra time per slow line, and $s\ge0$. A representation that frees more than
$\varphi$ bytes (a threshold, \S\ref{sec:accountant}) has $|S|\ge f(\varphi)M$, for a function $f$ that depends on the
class of representations considered.
\end{chainassumption}

\noindent This is a latency law, with penalty $\Pi_R=\tslow V$. For offloading whole lines,
$f(\varphi)=(\lfloor\varphi/b\rfloor+1)/M$; for lines compressed one by one at ratio $r$ (stored size over original
size), each slow, $f(\varphi)\approx\varphi/((1-r)C)$. The law is weak when penalties are small: for fast
decompression, or for regenerating an XOR-encoded line whose plaintext is trivially available, such as zeros. It fails
when a complete path elsewhere answers sooner. It does not cover copying lines back while the chain runs, since the
slow lines then change.

\begin{chainassumption}{2C}[Fresh challenges for the chain: ideal addresses]\label{ass:ro}
Given the whole history before the nonce is sent (earlier challenges, their answers and arrival times, and
the operator's earlier and current representations, in particular $S$), the addresses $a_1,\dots,a_k$ of a chain are independent and uniform on $\{0,\dots,M-1\}$.
\end{chainassumption}

\noindent This idealises the hash; we do not prove that a concrete hash meets it. For lower bounds, we need an
adversary that attains its floor for every number of slow lines:

\begin{chainassumption}{3C}[Attaining the floor, for the chain; lower bounds only]\label{ass:witness}
For each integer $1\le L\le M$ there is a representation $O_L$ that offloads $L$ whole lines
(freeing $Lb$ bytes) with a fixed slow set of $L$ lines, and that can send each correct answer at
any time $\ge\tau_H(k)+\tslow{} V-s$ of its choice.
\end{chainassumption}

\paragraph{Slow visits.} In this subsection, a window has $m$ challenges, each a chain of $k$ reads without fan-out;
Assumptions~\ref{ass:penalty} and~\ref{ass:ro} hold, and lower bounds also use Assumption~\ref{ass:witness}. Let the
slow lines be a fixed set of $L$ lines, a fraction $p=L/M$ of all lines. Let $V_L$ be the number of distinct lines of
the set that one chain visits; its mean $\mu_L=\E[V_L]$ is about $kp$ when $k\ll M$. Let
\[
  A_L(x)=\Prob[V_L\le x]
\]
($A$ for acceptance) be the probability that one chain visits at most $x$ of the slow lines. An adversary meets the
deadline only if its extra time $\tslow V_L$ fits in $\Delta+s$, the width of the delay range plus what it can shave,
that is, if $V_L\le V^\star=(\Delta+s)/\tslow$, a fraction $f^\star=V^\star/k$ of the reads. So $A_L(V^\star)$ bounds
the probability that it passes one challenge. $V_L$ is never more than the binomial number of reads that land in the
set, $\Bin(k,p)$, and it rarely falls far below its mean: a Chernoff bound applies, because one hit makes others no more
likely~\cite{dubhashi1998balls} (Lemma~\ref{lem:hits}).

An operator \emph{has $L$ slow lines} if its slow set has at least $L$ lines at every challenge ($|S|\ge L$). The
representation $O_L$ frees $Lb$ bytes, so residency soundness must reject it for every $\varphi<Lb$.

\paragraph{Impossibility for the chain.} Suppose, as in Theorem~\ref{thm:impossible}, that a schedule $D^\ast$ and the
schedule $D^\ast+w$, with every delay longer by $w$, are both admissible. The adversary $O_L$ has its answer ready
within $\tau_H(k)+w$ whenever its chain visits at most $(w+s)/\tslow$ slow lines, since their extra time then fits in
$w$ plus what it shaves. It can wait, so that its answers arrive as honest answers would under $D^\ast+w$. Every test
with timing completeness $\alpha$ therefore accepts it under $D^\ast$ with probability at least
$A_L((w+s)/\tslow)^m-\alpha$. If $w\ge k\tslow-s$, even a chain whose every read is slow fits, since a chain visits at
most $k$ distinct lines. The adversary then passes with probability at least $1-\alpha$ however many lines it
offloads ($L\le M$), and no test has residency soundness with $\alpha+\beta<1$, for any $\varphi<C$.

\paragraph{Bounded delay.} In the $\Delta$-bounded model, the single chain's floor is at most $\tau^\star$
(\S\ref{sec:general}) exactly when the chain visits at most $V^\star$ slow lines, and Theorem~\ref{thm:deadline} gives:

\begin{theorem}[$\Delta$-bounded model]\label{thm:bounded}
\leavevmode
\begin{enumerate}[label=(\alph*),leftmargin=*,nosep]
\item The deadline test has $\alpha=0$, and accepts every operator with $L$ slow lines with probability at most
$A_L(V^\star)^m$, under every admissible schedule, even if the operator adapts between challenges.
\item An operator using $O_L$ (Assumption~\ref{ass:witness}) can send its answers so that every test with timing completeness $\alpha$ accepts it under $D\equiv d$ with probability at least $A_L(V^\star)^m-\alpha$.
\end{enumerate}
\end{theorem}

\noindent By (a) and (b), no test that never rejects an honest operator does better in the worst case. Without a hard
maximum delay, the deadline can sit at a high percentile $Q$ of the honest arrival time, measured independently of the
operator (Theorem~\ref{thm:impossible}), with $\Delta=Q-\tau_H(k)-d$. If each honest answer is late with probability at
most $\epsilon$, then $\alpha\le\min\{1,m\epsilon\}$ (Appendix~\ref{app:stoch} gives numbers). A later deadline gives an
adversary more time; when honest times spread widely compared with $\tslow$, the mean test of Appendix~\ref{app:stoch}
can do better.

The next corollary says how large the hidden fraction $p$ must be to be caught. An adversary expects about $kp$ slow
visits, and $\Delta+s$ absorbs $V^\star$ of them:

\begin{corollary}[Threshold]\label{cor:threshold}
Let $0<\gamma<1$ and $m=1$. If $\mu_L\ge V^\star/(1-\gamma)$, then $A_L(V^\star)\le e^{-\gamma^2\mu_L/2}$.
If $kp\le V^\star/(1+\gamma)$, then $A_L(V^\star)\ge1-e^{-\gamma^2kp/(2+\gamma)}$.
\end{corollary}

\noindent To first order, passing turns to failing near $p\approx f^\star$, when $k\ll M$ (so that $\mu_L\approx kp$)
and $1\ll V^\star\ll\min\{k,L\}$; $f^\star$ is a nominal scale, and $A_L$ is the exact criterion. If
$V^\star\ge\min\{k,L\}$, an operator using $O_L$ always meets the deadline when $D\equiv d$. For a window, the largest
number of slow lines that passes with probability at least $\beta$ is the largest $L$ with $A_L(V^\star)^m\ge\beta$, if
there is one; it does not increase with $m$. Appendix~\ref{app:proofs} gives an example.

\paragraph{Random delay and freshness.} Under random delay, one late answer proves little. Appendix~\ref{app:stoch}
gives a test of the answers' average lateness (Theorem~\ref{thm:stoch}). Averaging removes the jitter but not the
shaving, and the test certifies only an average. With one chain per challenge in the $\Delta$-bounded model,
Theorem~\ref{thm:bounded}(a) gives, after every history, $\prej{}\ge1-A_L(V^\star)$ for representations covered by
Assumption~\ref{ass:penalty} with at least $L=\lceil f(\varphi)M\rceil$ slow lines, so Theorem~\ref{thm:fresh} applies.
Under random delay, false positives of single answers add up over many slots; we do not analyse freshness there.

\paragraph{Limits of the single chain.} On current GPUs, we see four reasons why Assumption~\ref{ass:penalty} may fail
or detection may be weak (Appendix~\ref{app:chain}). Some lines might be rebuilt about as fast as they are read. The
host processor may win a race of latency. Honest variation widens $\Delta$. Lines can be copied back during a
challenge, which the law does not cover. None of the published figures that we cite there measures this challenge, so
it is not known whether a single chain can certify sub-percent hidden fractions on current GPUs. Parallel chains
(\S\ref{sec:parallel}) turn the race of latency into a race of throughput, which an accelerator may win, at the price of
the limit of Corollary~\ref{cor:floor}.

\subsection{Parallel Chains: from a Latency Law to a Throughput Law}\label{sec:parallel}

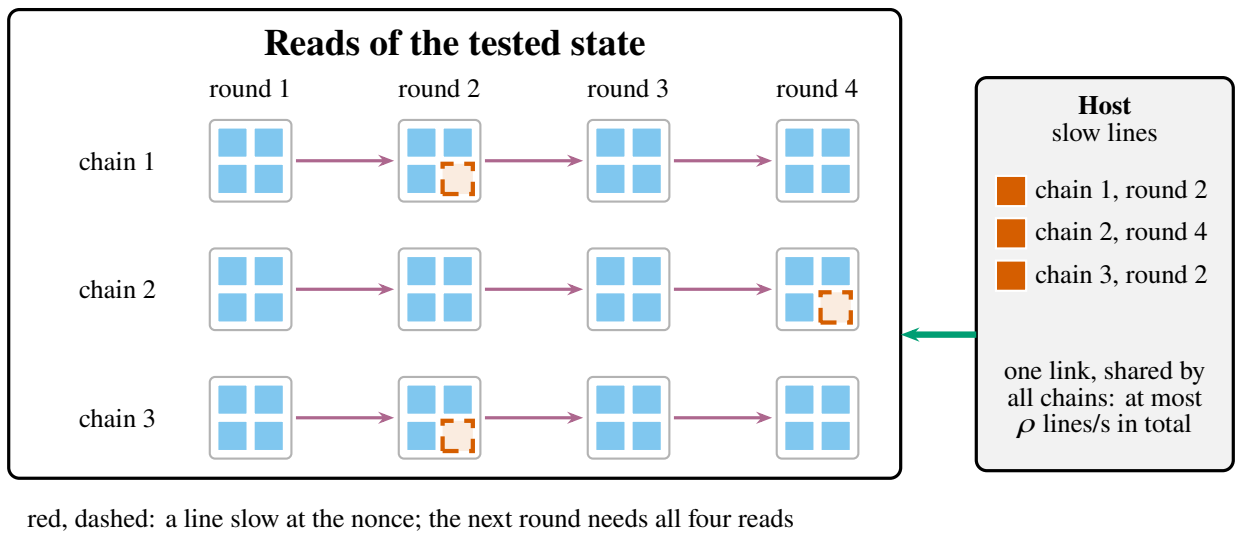
\begin{figure}[t]
\centering
\begin{tikzpicture}[x=1cm,y=1cm,font=\scriptsize,
  ln/.style={draw=white,fill=stateC!75,minimum size=0.2cm,inner sep=0pt},
  sl/.style={draw=slowC,densely dashed,thick,fill=slowC!12,minimum size=0.2cm,inner sep=0pt},
  hop/.style={-{Stealth[length=3pt]},semithick,readC!85!black},
  box/.style={draw,rounded corners=2pt,semithick}]
  \draw[box] (-0.65,0.1) rectangle (5.25,3.2);
  \node[font=\scriptsize\bfseries] at (2.3,2.98) {Reads of the tested state};
  \foreach \l in {1,...,4} \node[font=\tiny] at ({0.95+1.25*(\l-1)},2.68) {round \l};
  \foreach \ch/\y in {1/2.2,2/1.35,3/0.5}{
    \node[font=\tiny,anchor=east] at (0.45,\y) {chain \ch};
    \foreach \l in {1,...,4}{
      \pgfmathsetmacro{\x}{0.95+1.25*(\l-1)}
      \pgfmathtruncatemacro{\slow}{(\ch==1&&\l==2)||(\ch==3&&\l==2)||(\ch==2&&\l==4)}
      \draw[gray!60,rounded corners=1pt] ({\x-0.27},{\y-0.27}) rectangle ({\x+0.27},{\y+0.27});
      \node[ln] at ({\x-0.12},{\y+0.12}) {};
      \node[ln] at ({\x+0.12},{\y+0.12}) {};
      \node[ln] at ({\x-0.12},{\y-0.12}) {};
      \ifnum\slow=1 \node[sl] (s\ch\l) at ({\x+0.12},{\y-0.12}) {};
      \else \node[ln] at ({\x+0.12},{\y-0.12}) {}; \fi
      \ifnum\l<4 \draw[hop] ({\x+0.3},\y) -- ({\x+0.95},\y); \fi
    }}
  \draw[box,fill=gray!10] (5.75,0.15) rectangle (7.45,2.75);
  \node[font=\tiny,align=center] at (6.6,2.48) {\textbf{Host}\\[-1pt]slow lines};
  \foreach \y/\t in {2.0/{chain 1, round 2},1.72/{chain 2, round 4},1.44/{chain 3, round 2}}{
    \node[ln,fill=slowC] at (5.98,\y) {};
    \node[font=\tiny,anchor=west,inner sep=1pt] at (6.1,\y) {\t};}
  \draw[-{Stealth[length=3.5pt]},very thick,linkC] (5.75,1.05) -- (5.25,1.05);
  \node[font=\tiny,align=center] at (6.6,0.62) {one link, shared by\\[-1pt]all chains: at most\\[-1pt]$\rho$ lines/s in total};
  \node[font=\tiny,anchor=north west] at (-0.65,0.02) {red, dashed: a line slow at the nonce; the next round needs all four reads};
\end{tikzpicture}
\caption{Many chains with fan-out (\S\ref{sec:parallel}), an idealised design (VerificationArena's is one such), here with $c=3$ chains of $\ell=4$
rounds and $\nu=4$ reads per round (VerificationArena: $c=4{,}224$, $\ell=1{,}200$, $\nu=8$). In each round, a chain
reads $\nu$ lines at once, at addresses given by its current value, then hashes them with its current value into its next value. For one
chain, the cost law charges each round that reads a new slow line once (Assumption~\ref{ass:fanout}). For many
chains, we assume that the $V$ distinct slow lines that the challenge reads must arrive while the answer is processed,
at no more than $\rho$ lines per second in total (Assumption~\ref{ass:throughput}); then no correct answer takes less
than $V/\rho$.}\label{fig:fanout}
\end{figure}
\paragraph{Parallel chains with fan-out.} A challenge can change the single chain in two ways: run many chains at
once, and, in each round, let a chain read several lines at once (fan-out). Figure~\ref{fig:fanout} shows three chains of four rounds,
each reading four lines per round. SASH's
VerificationArena~\cite{sash2026arena} does both. As we read its design, the many chains are there to keep the
server's processor from keeping up, and fan-out is there to make one slow line delay a whole round. A challenge runs
$c$ chains of $\ell$ rounds, with $\nu$ reads per round, so it makes $k=c\ell\nu$ reads; an answer is correct if the
last value of every chain is correct. VerificationArena uses $c=4{,}224$, $\ell=1{,}200$ and $\nu=8$ reads of
128 bytes, so $k\approx4.06\times10^7$. We take the honest time $\tau_H>0$ as known; Appendix~\ref{app:parallel}
describes the design and its reported timings. Its reads fall in a range of the state that the nonce chooses. The
assumption below idealises the hash as before and draws every address from the whole state:

\begin{chainassumption}{2P}[Ideal addresses for parallel chains]\label{ass:ro-par}
Given the whole history before the nonce is sent (earlier challenges, their answers and arrival times, and
the operator's earlier and current representations, in particular its slow lines), the $k$ addresses of a
challenge are independent and uniform on $\{0,\dots,M-1\}$.
\end{chainassumption}

\paragraph{One chain with fan-out.} The rounds of a chain follow each other, and a round must wait for all its reads.
Slow reads in the same round can be fetched together, so we charge a round once, however many of its lines are slow:

\begin{chainassumption}{1F}[Latency law for a chain with fan-out]\label{ass:fanout}
The representation, fixed as in Assumption~\ref{ass:cost}, determines the set $S$ of its slow lines, which stays the
same until the answer is handed off. With one chain ($c=1$), any correct answer is handed off at least $\tau_H+\tslow Y-s$ after the nonce, where $Y$ is the number of rounds
that read a line of $S$ not read in an earlier round.
\end{chainassumption}

\noindent With one chain, this is still a latency law, with penalty $\tslow Y$.

\begin{proposition}[Fan-out]\label{prop:fanout}
Under Assumptions~\ref{ass:ro-par} and~\ref{ass:fanout}, with $c=1$ and in the $\Delta$-bounded model,
the deadline test accepts every operator with $L$ slow lines with probability at most
$\Prob[\Bin(\ell,q)\le V^\star]^m$, where $q=1-(1-\max\{L-\ell\nu,0\}/M)^\nu$ and $V^\star=(\Delta+s)/\tslow$, even
if the operator adapts between challenges.
\end{proposition}

\noindent Fan-out makes slow rounds likely: early in a chain, a round reads a slow line with probability about
$1-(1-p)^\nu$ rather than $p$, about 47\% for $p=1\%$ and $\nu=64$. With several chains, however, slow reads of
different chains can overlap in time, queue on a shared link, or be served once for two chains that read the same
line, so their extra times need not add up. For several chains we therefore use a throughput law.

\paragraph{Many chains: the throughput law.} A \emph{route} is a way of serving slow lines, such as a slower tier across
a link, or regeneration. Its \emph{throughput} is the number of lines that it can deliver per second during a
challenge: at most $B/b$ for a link that gives the operator $B$ bytes per second, if each line served this way needs
its $b$ bytes to cross the link. The law assumes that every distinct slow line that a challenge reads is delivered
through such routes while the answer is processed. Fresh, unpredictable addresses make this plausible, since no line
can be fetched ahead by its address, but they do not prove it.

\begin{chainassumption}{1T}[Throughput law]\label{ass:throughput}
The representation when the nonce is sent determines the set $S$ of its slow lines, and serves them,
between the operator's receipt of the nonce and the handoff of each answer, through routes of total throughput at most
$\rho>0$; any correct answer is handed off
at least $V/\rho$ after the nonce, where $V$ is the number of distinct lines of $S$ the challenge
reads.
\end{chainassumption}

\noindent The floor $\underline{\tau}_R=V/\rho$ bounds the whole processing time, not an extra time. Unlike
Assumption~\ref{ass:penalty}, this law covers copying lines back into $\fast$ during a challenge, since a line copied
back has crossed the same routes. It does not relate the bytes freed to the slow lines, so the bounds below are in
slow lines. How a rebuilt line is counted depends on the encoding (Appendix~\ref{app:parallel}). Let $A_L$ be as in
\S\ref{sec:results}, for $k=c\ell\nu$ reads, and $\tau^\star=\tau_H+\Delta$:

\begin{proposition}[Throughput]\label{prop:throughput}
Under Assumptions~\ref{ass:ro-par} and~\ref{ass:throughput}, in the $\Delta$-bounded model, the deadline
test accepts every operator with $L$ slow lines with probability at most $A_L(\rho\tau^\star)^m$, even if
the operator adapts between challenges. If $\mu_L\ge\rho\tau^\star/(1-\gamma)$ with $0<\gamma<1$, then
$A_L(\rho\tau^\star)\le e^{-\gamma^2\mu_L/2}$.
\end{proposition}

\noindent Shaving does not help here, since the fetches take $V/\rho$ however fast the rest runs. The server's
processor is one such route. If it answers from host memory ($L=M$), $\rho$ is at most the rate at which it reads random
lines, so the honest accelerator must read lines faster than that, $k/\tau_H>\rho$; this condition is necessary but not
sufficient. It is the reason for running many chains, and both rates can be measured.

\paragraph{The limit.} Let $\rho_H=k/\tau_H$ be the rate at which the honest operator reads lines:

\begin{corollary}[Limit]\label{cor:floor}
Under the assumptions of Proposition~\ref{prop:throughput}, let $\gamma>0$. If $p\le\rho/((1+\gamma)\rho_H)$,
then $A_L(\rho\tau^\star)\ge1-e^{-\gamma^2kp/(2+\gamma)}$, so the bound of Proposition~\ref{prop:throughput}
for a window of $m$ challenges is at least $1-me^{-\gamma^2kp/(2+\gamma)}$.
\end{corollary}

\noindent For a given window and a long enough challenge, the bound therefore does not certify a fraction $p$ a fixed
factor below $\rho/\rho_H$. Making the challenge longer does not help: it reads more slow lines, but it also gives the
routes more time to deliver them (Appendix~\ref{app:parallel} states the condition on the length).

Hardware figures give the size of $\rho/\rho_H$. If each honest read moves at least $b$ bytes from $\fast$, whose
bandwidth is $B_{\mathrm{F}}$, then $\rho_H\le B_{\mathrm{F}}/b$, and with $\rho=B/b$ the ratio is at least
$B/B_{\mathrm{F}}$. On an H200~\cite{nvidia2026h200}, this is at least 1.3\% if the operator can use 64\,GB/s of the
link to the host during a challenge. For an idealised sampler with VerificationArena's read count, taking either of
its reported timings as $\tau_H$ gives about 4\% to 5\% (Appendix~\ref{app:parallel}). These figures put
VerificationArena's timings into our bound; they say nothing about its acceptance rule. The throughput law thus cannot
rule out an adversary that keeps up to about a percent of its state (a few percent with the substituted timings) in
host memory and fetches what a challenge reads. It does not show that such an adversary meets the deadline, which also
depends on latency (Proposition~\ref{prop:fanout}, which we have not extended to several chains).

\paragraph{Filling the link.} VerificationArena reports that its stream takes 98\% of the usable inbound bandwidth of
the H200's link, leaving about 1\,GB/s unchecked~\cite{sash2026arena}. Usable bandwidth is below the rating, and this
remainder is a report, not an enforced cap on other traffic. If the operator could use only that part during a
challenge, the lower bound on $\rho/\rho_H$ would fall to about 0.02\%. But an operator that is free to schedule can
delay the stream for the short time that a challenge runs, use the whole link, and catch up afterwards if the link has
spare capacity then. Unless a minimum service of the stream, disjoint from the transfers that serve missing lines, is
established during the challenge, the safe cap stays $\rho=B/b$. Filling the link limits instead what fetching costs
over time (Lemma~\ref{lem:conservation}, Appendix~\ref{app:parallel}); Section~\ref{sec:link} analyses the stream
itself.

\subsection{The Encoding}\label{sec:encoding}

\paragraph{Rebuilding a line.} Both laws depend on the encoding. The single chain's law assumes that a slow line costs
at least $\tslow$, and the throughput law that every distinct slow line is served through routes of bounded total
throughput, rebuilding included. Write the stored line as $x_i=E(\kappa,i,p_i)$: the encoding $E$ of the plaintext
line $p_i$, under a seed $\kappa$ and the line's index. In the proposal's design the operator decodes, so it knows
$\kappa$. An operator that can evaluate $E$ and produce the plaintext cheaply can then rebuild a missing line instead
of storing it. It makes the plaintext (time $t_p$), then encodes it (time $t_E$), in place of the read (time
$t_{\mathrm{read}}$):

\begin{proposition}[Regeneration]\label{prop:regen}
Let each stored line be $x_i=E(\kappa,i,p_i)$. An operator that can produce $p_i$ in time $t_p$, and then
$E(\kappa,i,p_i)$ in time $t_E$ (delivery to the chain's hash included), serves $x_i$ in at most
$t_p+t_E-t_{\mathrm{read}}$ more time than the read it replaces, the rest of the step unchanged.
\end{proposition}

\noindent This bounds one way of serving a line, not the floor of a whole answer. The route adds time only if
$t_p+t_E>t_{\mathrm{read}}$. For cheap plaintext, such as all-zero filler ($t_p\approx0$), encoding a single line on its
own must take longer than reading it, as the proposal states~\cite{sash2026memexh}. Decoding in bulk, and encoding the
state that the workload writes, such as the KV cache, can be fast. The proposal's example is XOR with a pseudorandom
keystream generated from the seed, $E(\kappa,i,p_i)=p_i\oplus G(\kappa,i)$, for which $t_E$ is the time of one keystream
block and an XOR, plus delivery to the chain's hash. The operator can compute them on its fastest device. In one of our
tests, with a cheap counter-based pad, rebuilding kept the median answer below the honest one over a range of rebuilt
shares on both 64-read shapes (\S\ref{sec:measured}). For a cryptographic keystream, this cost has not been measured.
The proposal also names, as the ideal, an encoding that decodes faster than it encodes. We state this ideal as a
conjecture; encodings that are costly to produce exist in other settings (\S\ref{sec:related},
Appendix~\ref{app:encoding}).

\begin{conjecture}[Sealed state]\label{conj:seal}
There are encodings that the inventoried GPU decodes at $O(t_0)$ cost per line, and fast enough to keep
up with the workload's memory reads, such that an
operator whose only input is the plaintext line, the seed, the line's index and the public algorithm
(no stored data that depends on the encoding) needs time at least $t_{\mathrm{seal}}\gg t_0$ on the
inventoried hardware to produce that line.
\end{conjecture}

\noindent The conjecture concerns rebuilding a line from scratch only, not data derived from the encoding that the
operator keeps. Fast decoding also invites the \emph{seal-stacking} attack, known from proofs of replication, which
show that separate copies of data are stored~\cite{cryptonet2023sealstack}. The operator declares a second region whose
plaintext is the encoding of the first, keeps only the second, and serves a line of the first by decoding once, which
can cost far less than $t_{\mathrm{seal}}$. Fixing all declared plaintext before the auditor reveals the seed, or
letting the auditor fix it (as for all-zero filler), removes the choice that the attack needs, if the encoded values
are then unpredictable to the operator (Appendix~\ref{app:encoding}).

\paragraph{Filler.} Memory that the declared workload does not use must still hold content that challenges read;
otherwise it is free for undeclared work. Nothing ever decodes the filler, so the auditor can supply it: random lines,
or lines from a pseudorandom function under a key that only the auditor holds. Without the key or any information kept
about a line, an efficient operator can do no appreciably better than guess it. The price is sending new filler when
the declared layout changes, and such changes must follow from the declared workload. Proofs of secure erasure rest on
a related idea~\cite{perito2010secure}.

In short, memory exhaustion needs a property about time: rebuilding a line must take longer than reading it (single
chain), or missing lines must be served at a bounded total rate (many chains).

\paragraph{Comparing challenges.} The single chain and parallel chains are examples of two kinds of cost law; other
challenges may do better. At the same error rates and window, we compare challenges by three criteria:
\begin{itemize}[leftmargin=*,nosep]
\item \emph{sensitivity}: how little hidden memory a challenge can catch (the smallest hidden share that it certifies);
\item \emph{cost}: how much it slows the honest operator (the workload's time that honest answers take, and the slack
$\Delta$ that honest variation needs);
\item \emph{robustness}: how hard it is for an adversary to get around it (how few ways of serving a line could break
its cost law, and how little must be measured and trusted).
\end{itemize}
A challenge is better than another if it is no worse on all three and better on one. We have not shown that either
example is better than the other. The single chain can certify slow shares down to about $V^\star/k$, in the regime of
Corollary~\ref{cor:threshold}, but it is fragile: the host processor may win its race of latency
(Appendix~\ref{app:chain}). Parallel chains are robust, since their law covers overlapping fetches and copying back,
but for a long enough challenge their bound cannot certify slow shares a fixed factor below $\rho/\rho_H$
(Corollary~\ref{cor:floor}). Both count slow lines, not bytes freed. The shape of a challenge also matters in practice:
on an H100 server, the size of its lines and the number of reads per round changed how early timing detected a slower
route (\S\ref{sec:measured}). Finding better challenges, and testing them on hardware, is open (\S\ref{sec:sash}).

\paragraph{Requirements.} The upper part of Table~\ref{tab:checks} (Appendix~\ref{app:checks}) collects the
implementation requirements that follow from this section and \S\ref{sec:general}: conditions that whoever builds or
deploys the protocol must verify, rather than tests that the auditor runs. Meeting them is not enough for a guarantee,
since the cost law must also hold on the hardware, and measurements alone cannot establish it (\S\ref{sec:sash}).

\section{Link Exhaustion}\label{sec:link}

Link exhaustion adds the auditor's stream to the memory check of \S\ref{sec:memory}. This section asks what checking the
stream can show. A rate test could bound the operator's own use of the link at best on average, and only if it established that the stream crossed the link, which is open for VerificationArena's test. The challenges' reads of
the buffer can do more: under three conditions, they catch an operator that keeps part of the buffer missing in the
same way as missing lines of the state.

\paragraph{Two tests of the stream.} A stream can be tested in two ways, and VerificationArena, where the stream is
random data that the auditor sends, uses both~\cite{sash2026arena}. First, the timed challenges also read the buffer.
Second, the operator signals each piece of the stream that arrives. The auditor time-stamps the signals
and checks that they arrive at no less than a \emph{minimum rate} set by honest runs (Appendix~\ref{app:link}
gives the details of this rule).

\paragraph{The rate test.} Link exhaustion suits workloads that need little of the link; its authors expect inference
to send only tokens over it~\cite{sash2026arena}. If the stream's bytes cross the link at an average wall-time rate of
at least $B_{\mathrm{min}}$ over a period, Lemma~\ref{lem:conservation} caps the operator's own inbound traffic at
$B-B_{\mathrm{min}}$ on average over that period, but not over shorter intervals within it. VerificationArena's rate test does not observe this premise directly. It times the operator's signals rather than the
transfers themselves, and it credits periods in which the auditor itself stalled. Whether passing the rate test implies the premise is open.

\paragraph{The buffer test.} The rest of this section concerns the challenges' reads of the buffer. A buffer line none
of whose stream content is in $\fast$ at the nonce is \emph{slow}. The test can only work if the stream must cross the
link, since a stream that the accelerator can produce itself in time proves nothing:

\begin{proposition}[Seeded streams]\label{prop:seeded}
Suppose a representation answers every challenge correctly, with the same processing time as the honest
operator, while bringing none of the stream across the link (for example, if regenerating buffer lines
from a seed on the accelerator adds nothing to the time of an answer). Then every test with timing completeness $\alpha$ accepts it with probability at least $1-\alpha$, and the stream reserves none of the
link.
\end{proposition}

\noindent The stream must therefore come from outside the accelerator, over this link, for example from the auditor,
as in VerificationArena. We then assume three conditions (Appendix~\ref{app:link} gives further details):
\begin{enumerate}[label=(\alph*),leftmargin=*,nosep]
\item \emph{The stream must cross the link:} without this link, the accelerator cannot obtain the stream content in time
to answer.
\item \emph{Fixed readable lines:} by the time the nonce is sent, the auditor's random choices alone fix
$M_{\mathrm r}\ge1$ \emph{readable} lines, and each challenge reads $1\le k_{\mathrm{buf}}\le k$ of them, drawn
independently and uniformly given the history. A readable line is slow if none of its content is in $\fast$ at the
nonce.
\item \emph{A cap on fetching:} every correct answer must bring its $V$ distinct slow readable lines into $\fast$ over the
link, whole, after the nonce. With $\rho=B/b$, this is the throughput law (Assumption~\ref{ass:throughput}) for these
lines.
\end{enumerate}
These conditions are assumptions of our model; they do not describe VerificationArena. As in \S\ref{sec:parallel}, the
cap uses the whole link. Under these conditions, the test bounds how often a window passes an operator that leaves at
least $L$ readable lines slow at every challenge. It does not bound how much of the stream crossed the link over a
period.

\begin{table*}[t]
\centering
\caption{What our simulated adversaries achieved on one server with H100 GPUs (\S\ref{sec:measured} and
Appendix~\ref{app:measured} give the details). Each adversary chose a share of the lines, the \emph{missing lines}. When a
challenge read one, the adversary fetched it from somewhere other than the GPU's memory or rebuilt it. Except for SASH's
benchmark, the tests used our main challenge (64-byte lines, 64 reads per round, 1{,}024 chains). \emph{Timed by} names
the clock: the GPU's own (service time, which leaves out the launch path), the host's, or an auditor on another machine.
The \emph{smallest share detected} is the smallest tested share at which even the fastest answer was slower than the
slowest honest answer. The smallest share tested was 0.1\%, except for the stream. A dash marks a test that compared
only typical times. The \emph{slowdown} of the whole answer is the median answer at a share of 1\%, divided by the
median honest answer on the same clock. The shares are nominal, and for the stream and SASH's benchmark they apply to
chunks and pages. Notes: (a) In one run. In five later runs, timed differently on the GPU, from 0.1\% in two and 0.3\%
in three, with 5.2 to 7.8$\times$ at 1\%. (b) In 4 of 5 runs with single answers. (c) Against the honest program.
Slower than the plain read at 1\%, faster at 3\% and 10\%. (d) In a first run. Later runs,
timed differently, did not repeat it. (e) Tested at 1, 10, 50 and 100\%. 1.2$\times$ for the 40 of 100 answers that read
a missing line. (f) All reads from host memory, against the GPU's answer. 9 to
24$\times$ over 27 settings. (g) VerificationArena's
challenge, GPU events with no hold. Against the benchmark's own time with everything stored, not an honest answer.}
\label{tab:glance}
\vspace{4pt}
\small
\begin{tabularx}{\textwidth}{@{}>{\raggedright\arraybackslash}p{7.6cm}>{\raggedright\arraybackslash}p{2.4cm}>{\raggedright\arraybackslash}p{2.4cm}>{\raggedright\arraybackslash}X@{}}
\toprule
Attack & Timed by & Smallest share detected & Slowdown at 1\%\\
\midrule
\multicolumn{4}{@{}l}{\emph{Offloading: the missing lines are kept in slower memory}}\\[1pt]
\quad Read by the GPU from host memory & GPU & \textbf{0.1\%}$^{a}$ & \textbf{8.2}$\times$\\
\noalign{\vskip3pt{\color{black!30}\hrule height 0.3pt}\vskip3pt}
\quad Read by the GPU from host memory & another machine & \textbf{1\%}$^{b}$ & \textbf{1.7 to 2.9}$\times$ (5 runs)\\
\noalign{\vskip3pt{\color{black!30}\hrule height 0.3pt}\vskip3pt}
\quad Copied to the GPU in batches by the processors & host & \textbf{0.1\%} & \textbf{10}$\times^{c}$\\
\noalign{\vskip3pt{\color{black!30}\hrule height 0.3pt}\vskip3pt}
\quad Read from a neighbouring GPU's memory & GPU & \textbf{1\%}$^{d}$ & \textbf{1.06}$\times$\\
\noalign{\vskip3pt{\color{black!30}\hrule height 0.3pt}\vskip3pt}
\quad Stream chunks skipped on the way to the GPU & GPU & \textbf{10\%}$^{e}$ & \textbf{1.01}$\times^{e}$\\
\midrule
\multicolumn{4}{@{}l}{\emph{Answering on the server's processors instead of the GPU}}\\[1pt]
\quad The whole answer computed from host memory & host & -- & \textbf{19}$\times^{f}$\\
\midrule
\multicolumn{4}{@{}l}{\emph{Rebuilding: the missing lines are recomputed from all-zero data}}\\[1pt]
\quad With a cheap formula, in our test & GPU & \textbf{3 to 30\%} only & \textbf{1.03}$\times$\\
\noalign{\vskip3pt{\color{black!30}\hrule height 0.3pt}\vskip3pt}
\quad With SASH's encoding, in SASH's benchmark & GPU & -- & \textbf{5.1}$\times^{g}$\\
\bottomrule
\end{tabularx}
\end{table*}

\paragraph{Withheld stream.} Under these conditions, the check of the buffer is an instance with floor $V/\rho$, and
Theorem~\ref{thm:deadline} applies as in Proposition~\ref{prop:throughput}:

\begin{proposition}[Withheld stream]\label{prop:withheld}
Assume the three conditions above, with $\rho=B/b>0$, in the $\Delta$-bounded model with the deadline
test (deadline $\tau_H+d+\Delta$). For $1\le L\le M_{\mathrm r}$, let $V'$ be the number of distinct lines of
a fixed set of $L$ readable lines visited by $k_{\mathrm{buf}}$ independent uniform draws from the
$M_{\mathrm r}$, with mean $\mu'=L[1-(1-1/M_{\mathrm r})^{k_{\mathrm{buf}}}]$. If at least $L$ readable lines
are slow at every challenge, the deadline test accepts with probability at most $\Prob[V'\le\rho\tau^\star]^m$,
even if the operator adapts between challenges; this is at most $e^{-\gamma^2\mu'm/2}$ if
$\mu'\ge\rho\tau^\star/(1-\gamma)$, $0<\gamma<1$. If, for some $\gamma>0$,
$L/M_{\mathrm r}\le\rho\tau_H/((1+\gamma)k_{\mathrm{buf}})$, the bound is at least
$1-m\,e^{-\gamma^2k_{\mathrm{buf}}L/((2+\gamma)M_{\mathrm r})}$.
\end{proposition}

\noindent As for many chains, for a given window and a long enough run of buffer reads, the bound cannot certify a slow
share $p=L/M_{\mathrm r}$ a fixed factor below $(\rho/\rho_H)(k/k_{\mathrm{buf}})$, which is at least
$(B/B_{\mathrm{F}})(k/k_{\mathrm{buf}})$ if each honest read moves at least $b$ bytes of $\fast$
(\S\ref{sec:parallel}). Challenges should therefore read the buffer heavily: if only a share $k_{\mathrm{buf}}/k$ of the
reads falls in the buffer, the limit grows by $k/k_{\mathrm{buf}}$.

An adversary can receive the whole stream into host memory and copy into $\fast$ only what a challenge reads. If the
readable lines hold new content at each challenge, every readable line is slow at the nonce, and the window passes with
probability at most $\Prob[V'\le\rho\tau^\star]^m$ (Proposition~\ref{prop:withheld}). This is small when challenges
read, among enough readable lines, clearly more distinct lines than the link can carry within the deadline. The slow
share at a nonce is not the share of the stream withheld over a period; Appendix~\ref{app:link} says why they differ,
and how they relate is open.

\paragraph{A looped stream.} The stream need not be new data. VerificationArena sends a fixed 64\,GiB pool over and
over, filled with an AES keystream under a key that only its verifier holds, conceptually off the
host~\cite{sash2026arena}. A retained line need not cross again. Keeping lines uses the spare memory that memory
exhaustion leaves, so a pool much larger than that memory limits reuse. It does not make most of a pass cross: only
distinct slow lines read by a challenge must cross (condition (c)). The operator may know the pool's content; what it
must not have is a way to rebuild it in time on the accelerator, such as a short seed
(Proposition~\ref{prop:seeded}). If, in addition, no other timely route can supply this accelerator's pool, the pool
can sit in host memory, sent once by the auditor: only the challenges must come from outside, not the stream's
bandwidth. A pool distinct for each accelerator rules out sharing one pool, but not relaying it. We draw this
consequence informally from conditions (a)--(c) and do not prove it.

\paragraph{Freshness for the buffer.} For the buffer, a slot is \emph{deviating} if the representation fixed for it
would leave at least $L$ readable lines slow at any nonce sent in the slot, whichever readable lines the auditor fixes.
Under the three conditions and the $\Delta$-bounded model, Proposition~\ref{prop:withheld} with $m=1$ holds after every
history, so Theorem~\ref{thm:fresh} applies with $\prej=1-\Prob[V'\le\rho\tau^\star]$.

\paragraph{Neighbouring accelerators and scale.} We model one accelerator and its link to the host. Where accelerators
also exchange data over direct links, an adversary could pool the memory left free on several accelerators, and a
stream on the host link does not fill those links. A deployment can check every accelerator that shares direct links at
the same time. We argue informally that the space an adversary can then pool for additional data is at most the sum of
the space left free across those accelerators, though data that another accelerator already holds, such as a replica
of the same weights, can still be read from there. We neither prove nor test this. An auditor that sends separate
streams from outside must also supply $B_{\mathrm{str}}$ per accelerator: eight times as much for a server with eight
accelerators. Table~\ref{tab:checks} (Appendix~\ref{app:checks}) collects the implementation requirements that follow
from \S\ref{sec:general}, \S\ref{sec:memory} and this section.

\section{Measurements}\label{sec:measured}

The model rests on cost laws, which must hold on real hardware. This section reports timing tests on one server with
eight H100 SXM GPUs, to see what simple adversaries pay and where the model's assumptions are plausible or fail. The
tests show what the adversaries we tried paid; they cannot establish $\tslow$ or $\rho$, which must bound every
adversary (\S\ref{sec:sash}). Each GPU test used one H100 to answer. Table~\ref{tab:glance} summarises the results; Appendix~\ref{app:measured} gives the methods and
statistics.

\paragraph{Simulated adversaries.} Our adversaries were simulated, and no memory was freed. The state stayed in the
GPU's memory, and a full copy sat in host memory. For a chosen \emph{share} $p$ of the lines (at $p=1\%$, one line in a
hundred), the adversary read the copy in host memory instead. These tests therefore measure the time that a slower
route costs, not what the freed space could be used for. The challenge is the parallel challenge of
\S\ref{sec:parallel}, with $c=1{,}024$ chains of $\ell=64$ rounds, $\nu\in\{8,64\}$ reads per round and lines of
$b\in\{64,128\}$ bytes. We call each choice of line size, reads per round and number of chains a \emph{shape}; these tests use four shapes
(Table~\ref{tab:separation}), and $b=64$, $\nu=64$ is our \emph{main challenge}. Its answer is one 64-bit value that combines the last values of all chains. For each shape we timed, on the GPU, 100 honest answers and 100 answers at each share, and say that a share
was \emph{detected} if every one of its answers took longer than every honest answer. Where we compare groups of
answers instead, we say so, and then every median of a group must exceed every such median of the honest answers.

\paragraph{Routes.} One dependent read on a single chain took an estimated median of 381\,ns from the GPU's own memory
and 1{,}676 to 2{,}136\,ns from host memory (64-byte lines; 1 to 60\,GiB of host memory). With many chains, the best
observed rates at 64 bytes in one sweep were $2.2\times10^{10}$ line visits per second from the GPU's own memory,
$3.1\times10^{7}$ from host memory read by the GPU, and $4.8\times10^{8}$ when 32 processor threads did the work from
host memory ($8.1\times10^{8}$ with 208 threads in a later sweep).

\begin{table}[H]
\centering
\caption{Host memory: first tested share $p$ that was detected (one run per shape; GPU service time, which leaves out
the launch path), and the ratio $\hat\rho/\hat\rho_H$ of the host route's best observed rate in a separate sweep (one
workload, not a cap on the route) to $k$ divided by the median honest time of the shape. Tested shares: 0.1, 0.3, 1, 3
and 10\%.}
\label{tab:separation}
\small
\begin{tabular}{rrrr}
\toprule
$b$ (bytes) & $\nu$ & first $p$ & $\hat\rho/\hat\rho_H$\\
\midrule
64 & 64 & 0.1\% & 0.16\%\\
64 & 8 & 0.3\% & 0.61\%\\
128 & 8 & 1\% & 0.75\%\\
128 & 64 & 0.3\% & 0.30\%\\
\bottomrule
\end{tabular}
\end{table}

\paragraph{Offloading to host memory.} On every shape of Table~\ref{tab:separation}, a share of 1\% was detected, near the shape's ratio of 0.16 to
0.75\% (Table~\ref{tab:separation}). On our main challenge, 0.1\% was detected, and the median answer took 0.218\,ms
honest and 1.78\,ms at 1\%, 8.2 times as long. The table compares two samples on one clock; its ratio is not the ratio
$\rho/\rho_H$ of Corollary~\ref{cor:floor}, whose conditions are stated in \S\ref{sec:parallel}.

\paragraph{The server's processors.} In separate tests, our program on the server's processors, with 208 threads
allowed on 208 of the 224 logical processors, answered the same kinds of challenge from host memory. Across 27 matched
shapes, its best median time was 9.1 to 24.4 times the GPU's best median warm response time, the time that the host
takes to get the GPU's answer. Our program was slower at every matched shape. We did not test a deadline.

\paragraph{Batched fetches.} Processor threads that gather the offloaded lines and copy them to the GPU in chunks
delivered up to $5.1\times10^{8}$ lines of 64 bytes per second in a separate test. At every tested share from 0.1 to
10\%, the fastest batched answer took longer than the slowest batched answer with nothing offloaded at the same shape
(100 answers per setting, or 20 for a larger challenge of 131{,}072 chains; host clock).

\paragraph{Rebuilding instead of reading.} In one run, the state was made from a cheap keyed formula (all-zero filler
XORed with a pad from a counter-based generator), and for a share $p$ of the lines the GPU computed the line instead of
reading it (100 answers per share, GPU service time; the stored copy stayed in place). On $b=128$, $\nu=64$ no tested
share was detected, and from 3\% the median rebuilding answer was faster than the honest one (0.377 against 0.415\,ms
at 10\%). On $b=64$, $\nu=64$, shares from 3 to 30\% were detected, but 50 and 90\% were not (median 0.210 against
0.219\,ms at 50\%). On the 8-read shapes, rebuilding was detected from 10\% (64-byte lines, except at 90\%) and from 3\%
(128-byte lines). The pad is cheap, not a cryptographic keystream, and whether rebuilding adds time depends on the
encoding (Proposition~\ref{prop:regen}). SASH's rebuild benchmark~\cite{sash2026arena}, run unchanged on an H100,
measures the other side, on VerificationArena's challenge over an 8\,GiB arena (one run, medians over 15 launches). With
their encoding, marking each page for rebuilding with probability 0.1\% added 17.0\,ms of GPU time to one answer, and 1\% added
25.1\,ms. The benchmark's own time with everything stored was 6.15\,ms. The benchmark times rebuilding; it does not test whether an
adversary is detected.

\paragraph{From another machine.} In five runs with host memory, an auditor on another node of the same cluster sent
the challenges and timed each answer on its clock. For each shape and share, including zero, each run interleaved four
blocks of 100 answers, reusing the schedule on repeats. On our main challenge, a share of 1\% was detected with single
answers in four of the five runs. It was detected in all five, with a gap of 1.0 to 1.4\,ms, when the auditor compared
medians of 10 consecutive answers with the largest such median of the honest answers. We chose this rule after seeing
the data, each session had only four honest blocks, and in one run the honest blocks missed a disturbed 20\,s. Of all
eleven outside runs (these five, and six with the neighbouring GPU below), four had repeated stretches of delayed
answers, some lasting seconds, with single answers up to 245\,ms late. We did not identify their source. In the 17
sessions whose slowest honest answer exceeded 5\,ms, no tested share had every answer above it.

\paragraph{The link stream.} In one run, a stream copied a 60\,GiB pool in host memory, in 32\,MiB chunks, into a ring
on the GPU at 55.3\,GB/s (best bulk rate measured on this link: 55.6\,GB/s). The honest median service time rose by 9
and 11\% (64 and 8 reads per round). A simulated adversary skipped a share of the chunks, fetched the skipped lines from
host memory when a challenge read them, and kept copying the other chunks. On our main challenge, at 10\% skipped, all
100 answers took longer than every honest answer; at 1\%, so did the 40 answers whose readable chunks included a
skipped one, and none of the others. With 8 reads per round, at 10\% skipped, 98 of 100 answers took longer than every
honest answer. An adversary that pauses its copying during a challenge could also avoid part of the cost that the
stream added to the honest answers; a saving that grows with the challenge would fall outside the fixed shaving of
\S\ref{sec:model}. We did not measure it.

\paragraph{A neighbouring GPU.} Our model covers one accelerator and its link to the host, not a second accelerator
reached over direct links. To see how much room such a neighbour gives, we also offloaded reads to a copy on a
neighbouring H100 that had no other work and whose memory we did not challenge: the adversary's best case for space. A
dependent 64-byte read took an estimated median of 1{,}040\,ns, and in the many-chain sweep of `Routes' the route
delivered up to $4.2\times10^{9}$ line visits per second. In a first run, timed by GPU service time, shares were
detected from 1 to 3\% on three shapes and from 20\% on the largest. From another machine, single answers detected only
a share of 90\%, on one shape and not in every run (Appendix~\ref{app:measured}). An unchecked neighbour is thus a good
hiding place, so a deployment must challenge every linked accelerator, and each accelerator's cost law must cover reads
from its neighbours. Challenging linked accelerators at the same time is meant to limit what they can lend each other, an argument of
\S\ref{sec:link} that we neither prove nor test; it does not help when a neighbour already holds the same data, such as a replica of the weights.

\paragraph{Summary.} With host memory, timing on the GPU detected small shares on every shape of Table~\ref{tab:separation}, and our program on the
server's processors was much slower than the GPU. Two obstacles remain. Data that is cheap to rebuild must be ruled out
by the encoding, and an auditor on another machine must cope with the spread of its clock and with rare delays of
unknown cause, which calls for a rule over many answers fixed in advance (\S\ref{sec:sash}). We have not shown that any
shape keeps a slower route visible against every adversary.

\section{Related Work}\label{sec:related}

Our model draws on three lines of work: concrete designs of timed memory challenges for compute accounting, proofs of
secure erasure, which are the closest formal work, and timed attestation and proofs of storage and space.

\paragraph{Timed memory challenges for compute accounting.} SASH's memory exhaustion and VerificationArena are the
running examples of this paper (\S\ref{sec:memory}, \S\ref{sec:link}). In the memory-state challenge of Petrie's
agenda~\cite{petrie2026agenda}, the operator commits frequently to checkpoints of its workloads. A verifier device
nearby sends a nonce to each of $N$ declared machines at once, and each machine must return a function of its state and
nonce. The function is designed to need large memory bandwidth, through random access over many chains in parallel,
and matrix multiplications, so that other hardware cannot easily serve it. A sample of answers is checked in zero
knowledge or by isolated recomputation. The design fits our interface as a candidate. To become an instance, it needs a
concrete encoding and function, and an honest time for one response or for the batch of $N$. To show detection, it also
needs a cost law strong enough to bound how often an adversary passes, which is not known; with many chains, the extra
times of slow reads can overlap or queue on a shared resource (\S\ref{sec:parallel}). Monfared et al.\ time a
bandwidth-bound test at random moments to check whether a large random dataset that the test initialises stays in a
GPU's memory~\cite{monfared2026timing}. Unlike our setting, the test prescribes the state instead of reading the
operator's own workload.

\paragraph{Memory accounting.} Concurrently, Amodo Design built a prototype of timed memory challenges for inference
on an H200~\cite{amodo2026memacct}. Each challenge is a single chain of 128 reads of 1\,MiB blocks, and each read
multiplies its block by a matrix that the nonce determines. The data is held in an encoding that is meant to be slow to
compute, under GPU-specific keys so that each GPU must hold its own copy. The verifier flags a window whose mean capped answer time exceeds an honest
baseline, which they assume to be trustworthy, by at least a threshold. Under assumptions that they list, they bound
the rates of false positives and false negatives. Their guarantee about missing data rests on a further assumption:
that missing a given share raises the capped mean by at least a given amount. They derive this amount from the smallest
slowdown per read of displaced data, measured for the attacks they know. In our terms, their chain can be modelled by a
latency law if this minimum slowdown holds for every representation considered, and their trusted baseline is one way to obtain the
knowledge of honest times that Theorem~\ref{thm:impossible} requires. In their simulation, data reloaded during a
challenge stopped the smallest detected share from falling below about 1.4\% beyond about 128 reads.
Corollary~\ref{cor:floor} gives a limit of a related kind for our throughput bound, for the same reason: a longer
challenge also leaves more time to move data. The two guarantees also differ in kind. Theirs concerns a share of
missing data averaged over time and GPUs. Ours bounds the probability that a window passes an operator with enough slow
lines at each challenge.

\paragraph{Proofs of secure erasure.} In proofs of secure erasure~\cite{perito2010secure,karvelas2014efficient}, a
device shows that it has overwritten its memory with data that the verifier prescribes, and the security of such proofs
need not rest on timing. One such protocol times each round so that a distant conspirator cannot answer. It lets the
conspirator give the device a new state before each round, but not during it, and it bounds the success of a device
that keeps less than the full memory~\cite{bursuc2024erasure}. There the data are the verifier's, and the conspirator is
either in time or not. Here the state is the operator's own, a slow copy can sit nearby at a cost, and the delay can be
bounded, random or unknown.

\paragraph{Timed attestation, storage and space.} Software-based attestation times the computation of a checksum, a
short digest of memory, on the attested
device~\cite{seshadri2004swatt,seshadri2005pioneer,armknecht2013framework,castelluccia2009difficulty}. There the
verifier knows the code; here a large private state must be resident. SAGE brings this to GPUs: a verifier in an Intel
SGX enclave, a protected region of the host processor, times a checksum kernel that occupies every streaming
multiprocessor of an A100 on the same host~\cite{ivanov2023sage}. This trusted timer is one PCIe hop away. Storage is
spot-checked~\cite{ateniese2007pdp,juels2007pors}. Proofs of space, which show that storage is
committed~\cite{dziembowski2015pos}, proofs of replication, which show that separate copies are
stored~\cite{fisch2019tight}, and hourglass schemes, which show that data is kept encoded~\cite{vandijk2012hourglass},
make encoded states costly to produce, but not per line of GPU memory.

\section{Open Problems and Next Steps}\label{sec:sash}

This paper is a first step. It gives a framework of resources and checks, the properties that a check should have, and
results that hold for all instances. Each memory challenge that we analyse, including the reads of the stream, can be stated as an instance under the assumptions given. It analyses memory challenges and link exhaustion, and derives the
implementation requirements that follow. We end with what is open and what we plan next.

\paragraph{Open problems.} The main open problem is a challenge whose cost law can be justified on real accelerators
for every adversary, not only measured for the adversaries we tried, and is strong enough to bound how often an
adversary passes. Part of it is an encoding that is fast to decode but slow to produce (Conjecture~\ref{conj:seal}), a
timed question related to incompressible encodings. For the tests, the best trade-off between false positives and
detection is open, for example for a test that tolerates a few late answers; so are freshness under random jitter and
correlated jitter. Finally, a deployment must handle three things that the model idealises: knowing which accelerator
answered, letting the operator re-declare its regions as the workload allocates and frees memory, and checking an
answer's content, by replay (which needs deterministic execution~\cite{petrie2026agenda}) or by proofs against
committed checkpoints~\cite{petrie2026agenda}.

\paragraph{Next steps.} Our H100 measurements (\S\ref{sec:measured}) show what simple adversaries paid on one server and
where the tests failed; timings alone cannot establish $\tslow$ or $\rho$, which bound every adversary. They point to
six steps.
\emph{The honest side.} We plan to time the honest answer with a trusted probe near the server, at every clock and
power state that the operator can reach, and to measure how much of the fixed overhead can be shaved; we did none of
the three.
\emph{Costly rebuilding.} Data made by a cheap formula could sometimes be rebuilt faster than it was read. We will
repeat the tests with an encoding designed to be slow to rebuild, such as VerificationArena's, and aim to argue its cost
rather than only measure it (Conjecture~\ref{conj:seal}).
\emph{Many chains and their shape.} We will model how lateness combines across chains, and measure for which numbers
of chains, reads per round and line sizes the slower routes stay visible. An auditor could then draw these at random
for each challenge, so that the operator has no single shape to plan for. The memory-state
challenge~\cite{petrie2026agenda} and other bandwidth-bound tests~\cite{monfared2026timing} raise the same questions.
\emph{The outside auditor.} From another machine, rare delays of unknown cause hid single answers. We plan either to
time near the server, or to fix a rule over many answers in advance, such as medians of groups or a trimmed mean, and
test it on fresh runs.
\emph{Link exhaustion.} We will test a stream that the auditor sends, with the auditor alone fixing which pieces a
challenge can read, against an adversary that pauses its copying while it answers.
\emph{Neighbouring accelerators and combined evidence.} We will check all linked accelerators at the same time, and
look for a way to handle replicas, which simultaneous checks do not cover. Memory evidence also leaves room for hidden
work that uses processing time but little memory. Proofs of useful work~\cite{komargodski2025pouw,kubu2026pouw} give
evidence of the computation done, and one research agenda suggests combining them with memory
challenges~\cite{petrie2026agenda}. We plan to extend the framework to processing time and to such combinations: which
hidden work each kind of evidence rules out, the joint error rates, and the trusted inputs that each needs.

\section*{Acknowledgments}\label{sec:ack}

We thank the Verifiable Compute Foundation (VCF) for access to the VCF Cluster, on which we ran all the H100 measurements of this paper, and Lucid Computing, which operates the cluster for VCF, for its support. We are grateful to James Petrie for his careful reading of a draft of this paper
and for many insightful discussions.

\section*{AI Disclosure}\label{sec:disclosure}

The research question, the model, the direction of the work and the claims are the authors'. We used AI assistants to draft and edit the text and proofs, and to write the code of the measurements, analyses and simulations. The authors ran the experiments, and are responsible for the content.

\bibliographystyle{plainurl}
\bibliography{refs}

\appendix
\onecolumn
\section{Implementation Requirements}\label{app:checks}

Table~\ref{tab:checks} lists what an implementation must ensure, why, and the result each requirement comes from. Rows 7, 8
and 13 use the deadline test with bounded delay.

\begin{table}[H]
\centering\small\renewcommand{\arraystretch}{1.15}
\begin{tabularx}{\textwidth}{@{}r>{\raggedright\arraybackslash}p{0.44\textwidth}>{\raggedright\arraybackslash}X>{\raggedright\arraybackslash}p{0.15\textwidth}@{}}
\toprule
& Requirement & Why & Result\\
\midrule
\multicolumn{4}{@{}l}{\emph{Memory challenges} (\S\ref{sec:memory})}\\\addlinespace[2pt]
1 & Honest arrival times are bounded, or calibrated independently of the operator & Otherwise a covered adversary that can match the honest arrivals by waiting is accepted as often as the honest operator it matches & Theorem~\ref{thm:impossible}\\\addlinespace[3pt]
2 & Given the history, the addresses of a challenge are independent and uniform over the tested lines & Premise of the bounds that count slow visits & Assumptions~\ref{ass:ro},~\ref{ass:ro-par}\\\addlinespace[3pt]
3 & Every representation that frees memory is covered by the cost law used, on every processor the operator has, or is excluded by other means & The bounds hold only under it & Assumptions~\ref{ass:cost},~\ref{ass:penalty}, \ref{ass:fanout},~\ref{ass:throughput}\\\addlinespace[3pt]
4 & Single chain: rebuilding a cheap line (zeros, unused memory, repeated weights) takes longer than reading it & Otherwise freeing it costs no time in that step & Proposition~\ref{prop:regen}\\\addlinespace[3pt]
5 & Declared plaintext is fixed, or set by the auditor, while the encoded values are still unpredictable & Removes the choice that seal stacking needs & \S\ref{sec:encoding}\\\addlinespace[3pt]
6 & The deadline covers honest variation: each honest answer is late with probability at most $\epsilon$ & The window rejection chance is then at most $m\epsilon$ & Theorem~\ref{thm:bounded} and the text after it\\\addlinespace[3pt]
7 & One chain: $A_L(V^\star)^m\le\beta$; it suffices that $V^\star\le(1-\gamma)\mu_L$ and $m\gamma^2\mu_L/2\ge\ln(1/\beta)$ for some $0<\gamma<1$ & Keeps the chance that an operator with $L$ slow lines passes the window at most $\beta$ & Theorem~\ref{thm:bounded}, Corollary~\ref{cor:threshold}\\\addlinespace[3pt]
8 & Many chains: $A_L(\rho\tau^\star)^m\le\beta$, with $\rho$ counting every route; if the host processor can answer, this needs $k/\tau_H>\rho$ & The same bound must cover answers from host memory too & Proposition~\ref{prop:throughput} and the text after it\\\addlinespace[3pt]
9 & For a long enough challenge, no claim from the throughput bound for slow shares a fixed factor below $\rho/\rho_H$; for the link to the host this is at least $B/B_{\mathrm F}$ if each honest read moves at least $b$ bytes of $\fast$ & A limit: for a fixed window and slow share, the bound approaches one as the challenge gets longer & Corollary~\ref{cor:floor}, \S\ref{sec:parallel}\\\addlinespace[3pt]
10 & Each slot's verdict is settled by its end, and the slot is challenged by an independent coin, drawn after its representation is fixed, with $(1-\pchal\prej)^h\le\bfresh$, where $\prej$ is a proved lower bound, after every history, on rejection given a challenge in a deviating slot & Keeps the chance that an operator deviates in at least $h$ slots and is never rejected at most $\bfresh$ & Theorem~\ref{thm:fresh}\\\addlinespace[3pt]
11 & The mean test is not used against part-time cheating & It certifies only an average: its bound needs the slow lines at every challenge of the window & Theorem~\ref{thm:stoch} and the text after it\\\addlinespace[3pt]
\midrule
\multicolumn{4}{@{}l}{\emph{Link exhaustion} (\S\ref{sec:link})}\\\addlinespace[2pt]
12 & No representation answers in the honest time without bringing the stream across the link & Matching every honest answer and time with zero stream bytes gives the same chance of passing and uses none of the link & Proposition~\ref{prop:seeded}\\\addlinespace[3pt]
13 & Conditions (a)--(c) of \S\ref{sec:link} hold, and $\Prob[V'\le\rho\tau^\star]^m\le\beta$ & Pass chance is at most $\beta$ if at least $L$ readable lines are slow at every challenge & Proposition~\ref{prop:withheld}\\\addlinespace[3pt]
14 & A minimum physical rate $B_{\mathrm{min}}$ of the stream over the link is established for an interval (VerificationArena's scores do not establish it) & Caps other inbound traffic at $B-B_{\mathrm{min}}$ on average over that interval & Lemma~\ref{lem:conservation}\\\addlinespace[3pt]
15 & During each challenge, a minimum service of the stream, disjoint from fetches, is enforced & Otherwise $\rho=B/b$: filling the link does not lower the limit & \S\ref{sec:parallel}\\\addlinespace[3pt]
\bottomrule
\end{tabularx}
\caption{Requirements for an implementation. A row is a premise of the cited result, a condition for a small error, or a
limit. Meeting all of them does not by itself give a guarantee.}\label{tab:checks}
\end{table}
\twocolumn

\section{The Single Chain under Random Delay}\label{app:stoch}

This appendix treats the single chain of \S\ref{sec:results} under random delay. Repetition removes jitter, not shaving.

\paragraph{Random delay.} Each delay is $D=d+J$. The jitters $J_1,J_2,\dots$ are independent and identically
distributed, with known mean $\mu$, and $\sigma$-sub-Gaussian: $\E[e^{\lambda(J-\mu)}]\le e^{\lambda^2\sigma^2/2}$ for
all real $\lambda$, so large deviations from $\mu$ are rare. They are independent of everything else, so this model
covers only variation that neither side controls, such as the network. The auditor knows $d+\mu$. Assumptions~\ref{ass:penalty} and~\ref{ass:ro} of \S\ref{sec:results} hold, and
Assumption~\ref{ass:witness} (attaining the floor) where an operator that attains the floor, or a lower bound, is claimed.

\paragraph{A deadline at a percentile.} If each honest answer is late with probability at most $\epsilon$, then
$\alpha\le\min\{1,m\epsilon\}$: for $\alpha\le1\%$ over 1,000 answers, $\epsilon\le10^{-5}$ suffices. If each of 1,000
independent answers is late with probability exactly $10^{-3}$ (a deadline at a 99.9th percentile), the window is rejected with probability
$1-(1-10^{-3})^{1000}\approx0.63$. We do not analyse tests that tolerate a few
late answers.

\paragraph{The mean test.} Without a hard bound, one late answer proves little. Let $g=\mu_L\tslow-s$, the gap between
the expected floor with $L$ slow lines and the honest time. The \emph{mean test} rejects a window if the mean of
$T_i-\tau_H(k)-d-\mu$ over its $m$ answers exceeds $g/2$, where $T_i$ is the arrival time of answer $i$: it averages
how much later than the honest mean the answers came. Averaging shrinks the jitter, not the shaving $s$. For jitter
with no noise, any $\sigma>0$ serves below; $(y)^+=\max\{y,0\}$.

\begin{theorem}[Random delay]\label{thm:stoch}
Let $g>0$ and $\sigma>0$.
(a) The mean test has timing completeness $\alpha\le e^{-mg^2/(8\sigma^2)}$.
(b) It accepts every operator with at least $L$ slow lines at every challenge of the window with probability at most
$e^{-mg^2/(32\sigma^2)}+e^{-mg^2/(8k\tslow^2)}$, even if the operator adapts between challenges.
(c) If $J$ is Gaussian with variance $\sigma^2$, an operator using $O_L$ (Assumption~\ref{ass:witness}) can send its
answers so that every test with timing completeness $\alpha$ accepts it with probability at least
$1-\alpha-\frac{\sqrt m}{2\sigma}\sqrt{\E[((\tslow{} V_L-s)^+)^2]}$.
\end{theorem}

\noindent So $m=O\big(1+(\sigma^2+k\tslow^2)\log(1/\min\{\alpha,\beta\})/g^2\big)$ challenges suffice. On the Gaussian
instance, with $\varphi<Lb$, every test with $\alpha+\beta\le1/2$ needs $m\ge\max\{1,\sigma^2/(\tslow^2(kp+k^2p^2))\}$;
the two match, for operators with at least $L$ slow lines, up to a constant and the logarithm when $kp\ge1$, $k\le M$, $s\le\mu_L\tslow/2$ and
$\sigma^2\ge k\tslow^2$ (Appendix~\ref{app:proofs}). If $s\ge\tslow{}\min\{k,L\}$, $O_L$ can hide every penalty, and no
test works.

The mean test judges an average, not each answer. An operator that answers a fraction $\theta<1/2$ of the challenges
as $O_L$ at minimum cost, and the rest honestly, has a mean excess near $\theta g<g/2$, and passes with probability
tending to 1 as $m$ grows. The deadline test judges each answer alone.

\section{Proofs}\label{app:proofs}

\paragraph{Conventions.} Challenge $i$ of a window is, for the single chain, chain $i$, with addresses
$a_{i,1},\dots,a_{i,k}$. $\mathcal{H}_{i-1}$ is the transcript before challenge~$i$'s nonce: the earlier nonces, the
earlier challenges' own randomness (for a chain, its addresses), answers and times, the operator's \emph{coins} (a party's random choices) and
state, and what the auditor's coins fix for challenge~$i$ before its nonce, its \emph{setting} (for the link, its readable
lines, \S\ref{sec:link}; Assumption~\ref{ass:fresh}). Before the nonce, the representation fixes a set $S_i$ of slow lines
($\mathcal{H}_{i-1}$-measurable). $V^{(i)}$ is the number of distinct lines of $S_i$ that chain $i$ visits (Assumption~\ref{ass:penalty}). The auditor's \emph{view} of a window is its own coins, the
nonces, the answers, Verify's output and the times $T_i$; its decision is a function of the view.
Verify is ideal; we take the correct answer to be
unique given the declared state, the challenge's setting, the nonce and the challenge's own randomness, so correct
answers and Verify's output on them are the same functions of these in all worlds compared below. The auditor's coins
set the nonces, the settings and when each challenge is sent; the answers and their times enter only Verify and its decision.
Protocols compared below differ only in this decision. $\Omega$ denotes the nonces, the challenges' own randomness (for a chain, its addresses), the auditor's coins and the operator's
coins; it has the same law in all compared worlds.

\begin{lemma}[Slow visits]\label{lem:hits}
(i) If $|S_i|\ge L$, then $\Prob[V^{(i)}\le x\mid\mathcal{H}_{i-1}]\le A_L(x)$ for every $x$, and there are i.i.d.\
$V'^{(i)}\le V^{(i)}$, each distributed as $V_L$.
(ii) For a fixed set $S$ of $L$ lines, the $V^{(i)}$ are i.i.d.\ copies of $V_L$, each at most the number of visits to
$S$ counted with repetitions, which is $\Bin(k,p)$.
(iii) $\mu_L=L(1-(1-1/M)^k)\ge kp(1-k/(2M))$, and $\Prob[V_L\le(1-\gamma)\mu_L]\le e^{-\gamma^2\mu_L/2}$ for
$0<\gamma<1$.
\end{lemma}
\begin{proof}
(i) Given $\mathcal{H}_{i-1}$, pick an $L$-subset $S'_i\subseteq S_i$ (a function of
$\mathcal{H}_{i-1}$) and let $V'^{(i)}$ be the number of distinct lines of $S'_i$ the chain visits; then
$V'^{(i)}\le V^{(i)}$. By Assumption~\ref{ass:ro} the addresses are i.i.d.\ uniform and independent of
$\mathcal{H}_{i-1}$, so given $\mathcal{H}_{i-1}$, $V'^{(i)}$ is distributed as $V_L$. Its conditional law
does not depend on $\mathcal{H}_{i-1}$, which contains $V'^{(1)},\dots,V'^{(i-1)}$; so the $V'^{(i)}$ are
i.i.d. (ii) For a fixed set, the same argument gives $V^{(i)}\sim V_L$, independent across challenges; a line visited counts once in $V^{(i)}$ and once per visit in the count with repetitions. (iii) Line $l$ of
the set is visited with probability $1-(1-1/M)^k\ge k/M-\binom k2/M^2$. The indicators that the lines
of the set are visited are nondecreasing functions of the numbers of draws that land on each line,
which are negatively associated; such indicators are negatively associated, and Chernoff's bounds
hold for sums of negatively associated indicators~\cite{dubhashi1998balls}.
\end{proof}

\begin{lemma}[Products over a window]\label{lem:product}
(i) Let $P_1,\dots,P_m$ be events such that $P_1,\dots,P_{i-1}$ are determined by $\mathcal{H}_{i-1}$ and
$\Prob[P_i\mid\mathcal{H}_{i-1}]\le a$ for every $i$. Then $\Prob[P_1\cap\dots\cap P_m]\le a^m$. (ii) If the operator
has $L$ slow lines and $P_i=\{V^{(i)}\le x\}$, then $\Prob[P_1\cap\dots\cap P_m]\le A_L(x)^m$.
\end{lemma}
\begin{proof}
(i) $\Prob[\bigcap_{j\le i}P_j]=\E[\mathbf 1_{\bigcap_{j<i}P_j}\Prob[P_i\mid\mathcal{H}_{i-1}]]\le
a\Prob[\bigcap_{j<i}P_j]$, and induction gives the claim. (ii) $P_1,\dots,P_{i-1}$ are determined by
$\mathcal{H}_{i-1}$, which contains the earlier addresses and slow sets, and by Lemma~\ref{lem:hits}(i),
$\Prob[P_i\mid\mathcal{H}_{i-1}]\le A_L(x)$; apply (i).
\end{proof}

\begin{lemma}[Padding coupling]\label{lem:coupling}
In a timing model given by a set of admissible schedules, let $D$ and $D'$ be admissible, with $D'_i=D_i+u_i$ and
$u_i\ge0$. Let $O$ be an operator facing $D$, and $\mathcal{E}$ an event of its run on which, at every challenge $i\le m$,
it hands off a correct answer within $\tau_H(k)+u_i$ of the nonce. Then an operator $O'$ with the same representations
as $O$ is accepted under $D$ by every test with timing completeness $\alpha$ with probability at least
$\Prob[\mathcal{E}]-\alpha$.
\end{lemma}
\begin{proof}
Let $O'$ run $O$, send each response that $O$ hands off within $\tau_H(k)+u_i$ of the nonce exactly $\tau_H(k)+u_i$
after it, and send any other response when $O$ sends it.
$O'$ changes only what happens after each handoff, which is not part of a representation (\S\ref{sec:model}); so
it has the same representations as $O$. $O'$ runs $O$ on $O$'s own send decisions. What $O$ receives (nonces,
settings, the times at which challenges are sent) is set by the auditor's coins, not by the answers or their times, so
$O$ runs inside $O'$ exactly as alone, and $\mathcal{E}$ is the same event. The wrapper does not inspect whether a
response is correct. On $\mathcal{E}$, under $D$, answer $i$ of $O'$ arrives
$\tau_H(k)+u_i+D_i$ after its nonce is sent. An honest operator under $D'$ answers at $\tau_H(k)+D_i+u_i$, the same
time, with the same content, since the correct answer is unique. The nonces and the times at which challenges are sent
are the same in both runs for the same $\Omega$. So, for the same $\Omega$, the two views coincide on $\mathcal{E}$.
Hence
\begin{align*}
\Prob[O'\text{ accepted}]&\ge\Prob[O'\text{ accepted}\wedge\mathcal{E}]\\
&=\Prob[\text{honest accepted under }D',\ \mathcal{E}]\\
&\ge\Prob[\mathcal{E}]-\alpha,
\end{align*}
using timing completeness on the admissible schedule $D'$ (Definition~\ref{def:props}, for every admissible schedule).
This is a lower bound on acceptance, so an upper bound on detection.
\end{proof}

\begin{proof}[Proof of Theorem~\ref{thm:impossible}]
(a) is Lemma~\ref{lem:coupling} with $D=D^\ast$ and $u_i=w$. (b) If an operator that deviates at every
challenge and obeys the cost law has $\Prob[\mathcal{E}]=1$, the operator $O'$ of the lemma deviates at every
challenge, obeys the cost law (it holds the same representations) and is accepted with probability at least
$1-\alpha$; so residency soundness at $\varphi$ needs $1-\alpha\le\beta$.
\end{proof}

\begin{proof}[Proof of Theorem~\ref{thm:deadline}]
(a) An honest answer arrives at $\tau_H(k)+D_i\le\tau_H(k)+d+\Delta$, so $\alpha=0$ under every admissible schedule.
Verify rejects wrong content, so an accepted answer is correct, and by Assumption~\ref{ass:cost} its processing time
$\tau^{(i)}$ is at least $\underline{\tau}^{(i)}$. It arrives at $\tau^{(i)}+D_i\ge \underline{\tau}^{(i)}+d$, so it meets the deadline only if
$\underline{\tau}^{(i)}\le\tau^\star$; this is the claim stated before the theorem. Let $P_i=\{\underline{\tau}^{(i)}\le\tau^\star\}$. The representation at challenge $i$ is fixed before its
nonce is sent, so it is determined by $\mathcal{H}_{i-1}$, as is the setting of challenge $i$, and $\underline{\tau}^{(i)}$
is determined by these, the nonce and the challenge's own randomness, which $\mathcal{H}_i$ contains; so $P_1,\dots,P_{i-1}$ are determined by
$\mathcal{H}_{i-1}$. By hypothesis, $\Prob[P_i\mid\mathcal{H}_{i-1}]\le a$. Acceptance implies $P_1\cap\dots\cap
P_m$, and Lemma~\ref{lem:product}(i) gives $a^m$. The argument allows the representation to depend on the history.
(b) In the $\Delta$-bounded model the adversary chooses the delays, so it knows $D$. Let $\mathcal{E}$ be the event
that the deadline test accepts the operator under $D$. On $\mathcal{E}$, each answer $i$ is correct and arrives by the
deadline, so it is sent, and so handed off, within $\tau_H(k)+u_i$ of the nonce, with $u_i=d+\Delta-D_i\ge0$; the copy of the lemma sends it no earlier than the operator did. The schedule with delays
$D_i+u_i=d+\Delta$ is admissible. Lemma~\ref{lem:coupling} gives an operator $O'$, with the same representations, that
every test with timing completeness $\alpha$ accepts under $D$ with probability at least
$\Prob[\mathcal{E}]-\alpha$. Let $O''$ send each answer at the later of the times at which the operator and $O'$ send
it. $O''$ only delays the operator's answers, has the same representations, and sends exactly as $O'$ does on
$\mathcal{E}$. The proof of the lemma uses $O'$ only on $\mathcal{E}$, so the same bound holds for $O''$. (c) $D\equiv d$ is admissible. Let the operator using $R$ send each answer at its floor
(Assumption~\ref{ass:wait}). The deadline test accepts it under $D\equiv d$ if $\underline{\tau}^{(i)}\le\tau^\star$ for
all $i\le m$; part (b) gives the claim.
\end{proof}

\begin{proof}[Proof of Theorem~\ref{thm:fresh}]
Let $\mathcal{G}_t$ be everything before slot $t$'s challenge coin, including the outcomes of slots
$1,\dots,t-1$ and the operator's choice of representation for slot $t$; the coin is independent of
$\mathcal{G}_t$. Let $N_t$ be the number of deviating slots among the first $t$ and $R_t$ the event that none of the
first $t$ slots leads to rejection; since each slot's outcome is settled by its end, $R_{t-1}$ is
$\mathcal{G}_t$-measurable. If
$\pchal\prej{}=1$, every deviating slot is challenged and rejects with probability 1, so the event has
probability 0. Otherwise let $Z_t=(1-\pchal\prej{})^{-N_t}\mathbf 1_{R_t}$, $Z_0=1$. If slot $t$ does not
deviate, $Z_t\le Z_{t-1}$. If it does, which is $\mathcal{G}_t$-measurable, the slot passes without
rejection with probability at most $1-\pchal\prej{}$ given $\mathcal{G}_t$, so
$\E[Z_t\mid\mathcal{G}_t]\le(1-\pchal\prej{})^{-N_{t-1}-1}(1-\pchal\prej{})\mathbf 1_{R_{t-1}}=Z_{t-1}$. Hence
$\E[Z_n]\le1$, where $n$ is the number of slots in the horizon. On the event that there is no
rejection in the $n$ slots and $N_n\ge h$, $Z_n\ge(1-\pchal\prej{})^{-h}$; Markov's
inequality gives the bound, and $1-x\le e^{-x}$ the second form.
\end{proof}

\begin{proof}[Proof of Lemma~\ref{lem:conservation}]
Over a period of length $t>0$ the link carries at most $Bt$ bytes, of which $(1-\omega)B_{\mathrm{str}}t$ are the
stream's; the operator's own inbound traffic, being in addition to it, is at most the rest, $(B-(1-\omega)B_{\mathrm{str}})t$.
\end{proof}

\begin{proof}[Proof of Lemma~\ref{lem:combine}]
The window is accepted exactly when every test accepts, so it is rejected exactly when some test rejects; for an
honest operator a union bound gives at most $\sum_j\alpha_j$. For the given operator, window acceptance implies
acceptance by each test, in particular by the test that accepts it with probability at most $\beta$.
\end{proof}

\begin{proof}[Proof of the single-chain form (\S\ref{sec:results})]
$O_L$ (Assumption~\ref{ass:witness}) is fixed, answers correctly and can send each answer at any time
at least $\tau_H(k)+\tslow V^{(i)}-s$, which is Assumption~\ref{ass:wait} with floor $\underline{\tau}^{(i)}=\tau_H(k)+\tslow V^{(i)}-s$. Let the operator
using $O_L$ send each answer at its floor. By Assumption~\ref{ass:penalty} it cannot hand off sooner, so it hands off a
correct answer within $\tau_H(k)+w$ of the nonce exactly when $\underline{\tau}^{(i)}\le\tau_H(k)+w$, that is, when
$V^{(i)}\le(w+s)/\tslow$, and Theorem~\ref{thm:impossible} applies with this event. By Lemma~\ref{lem:hits}(ii), the $V^{(i)}$ are i.i.d.\ copies of $V_L$, so
$\Prob[\mathcal{E}]=A_L((w+s)/\tslow)^m$. If $w\ge k\tslow-s$, then $\tslow{} V^{(i)}-s\le k\tslow-s\le w$
always, since $V^{(i)}\le k$, so $\Prob[\mathcal{E}]=1$; $O_L$ with $L=M$ frees $C$ bytes, so it violates
residency soundness for every $\varphi<C$.
\end{proof}

\begin{proof}[Proof of Theorem~\ref{thm:bounded}]
(a) By Assumption~\ref{ass:penalty}, the floor at challenge $i$ is $\underline{\tau}^{(i)}=\tau_H(k)+\tslow{} V^{(i)}-s$, which is at
most $\tau^\star=\tau_H(k)+\Delta$ exactly when $V^{(i)}\le V^\star$. By Lemma~\ref{lem:hits}(i), given
$\mathcal{H}_{i-1}$, this has probability at most $A_L(V^\star)$, also if the slow set changes between challenges;
Theorem~\ref{thm:deadline}(a) with $a=A_L(V^\star)$ gives the claim. (b) Theorem~\ref{thm:deadline}(c) with $R=O_L$,
whose floor is as in (a); by Lemma~\ref{lem:hits}(ii), $\Prob[V^{(i)}\le V^\star\text{ for all }i]=A_L(V^\star)^m$.
\end{proof}

\begin{proof}[Proof of Corollary~\ref{cor:threshold}]
If $\mu_L\ge V^\star/(1-\gamma)$ then $V^\star\le(1-\gamma)\mu_L$, and Lemma~\ref{lem:hits}(iii) gives
the first bound. If $kp\le V^\star/(1+\gamma)$, let $\tilde V\sim\Bin(k,p)$ be the count of visits with repetitions; by Lemma~\ref{lem:hits}(ii) and
Chernoff's upper-tail bound, $A_L(V^\star)\ge\Prob[\tilde V\le V^\star]\ge1-\Prob[\tilde V\ge(1+\gamma)kp]\ge
1-e^{-\gamma^2kp/(2+\gamma)}$.
\end{proof}

\noindent\emph{Example.} For an 80\,GB region of 64-byte lines ($M=1.25\times10^9$), $V^\star=10$,
$k=10^4$ ($f^\star=10^{-3}$) and $\beta=0.01$, the largest fraction $L/M$ that passes a window with
probability at least $\beta$ is $2.0\,f^\star$ for $m=1$, $0.96\,f^\star$ for $m=10$ and $0.43\,f^\star$ for
$m=1000$ (by exact recursion for $V_L$).

\begin{proof}[Proof of Theorem~\ref{thm:stoch}]
Write $Z_i=T_i-\tau_H(k)-d-\mu$; a window whose answers all pass Verify is rejected iff $\bar Z=\frac1m\sum_iZ_i>g/2$. The
$J_i-\mu$ are independent of each other and of $\Omega$, and $\sigma$-sub-Gaussian, so their mean $\bar J$
satisfies $\Prob[\bar J\ge t]\le e^{-mt^2/(2\sigma^2)}$, and likewise $\Prob[\bar J\le-t]$.

(a) For the honest operator $Z_i=J_i-\mu$, so $\alpha=\Prob[\bar J>g/2]\le e^{-mg^2/(8\sigma^2)}$.

(b) On acceptance every answer is correct, so, by Assumption~\ref{ass:penalty}, $Z_i\ge(J_i-\mu)+\tslow{} V^{(i)}-s$ (padding only increases $Z_i$).
Acceptance requires $\bar J+\tslow{}(\bar V-\mu_L)\le g/2-g=-g/2$, where $\bar V=\frac1m\sum_i V^{(i)}$. Hence
either $\bar J\le-g/4$, with probability at most $e^{-mg^2/(32\sigma^2)}$, or
$\sum_i V^{(i)}\le m\mu_L-mg/(4\tslow)$. By Lemma~\ref{lem:hits}(i), $\sum_i V^{(i)}\ge\sum_i V'^{(i)}$, a sum of $m$
i.i.d.\ copies of $V_L$. Such a sum has the law of a function of $mk$ independent uniform draws (the addresses of $m$ chains on fixed $L$-sets) that changes by at most 1 when one draw changes, so
McDiarmid's bounded-differences inequality~\cite{mcdiarmid1989bounded} gives $\Prob[\sum_i V'^{(i)}\le m\mu_L-t]\le e^{-2t^2/(mk)}$. With
$t=mg/(4\tslow)$ this is $e^{-mg^2/(8k\tslow^2)}$. A union bound gives the claim.

(c) Let $O_L$ send answer $i$ at processing time $\tau_H(k)+X_i$, with $X_i=(\tslow{} V^{(i)}-s)^+$, which
is feasible by Assumption~\ref{ass:witness}. Given $\Omega$, the $X_i$ are fixed, and the times are
independent $\mathcal{N}(\tau_H+d+\mu,\sigma^2)$ for the honest operator and
$\mathcal{N}(\tau_H+d+\mu+X_i,\sigma^2)$ for $O_L$, because the jitter is independent of $\Omega$, which includes the auditor's coins, and the auditor
observes it only through the times. The
Kullback--Leibler divergence of two Gaussians with equal variance and means $x$ apart is
$x^2/(2\sigma^2)$, and KL adds over independent coordinates. By the chain rule for the joint law of
$(\Omega,T_1,\dots,T_m)$, $\mathrm{KL}=\sum_i\E[X_i^2]/(2\sigma^2)=m\E[((\tslow{} V_L-s)^+)^2]/(2\sigma^2)$,
the $V^{(i)}$ being i.i.d.\ copies of $V_L$ (Lemma~\ref{lem:hits}(ii)). By Pinsker's inequality~\cite[Lemma~2.5(i)]{tsybakov2009introduction} the total variation
distance (largest difference in the probability of an event) between the two laws of
$(\Omega,T_1,\dots,T_m)$ is at most $\sqrt{\mathrm{KL}/2}$; the view is a function of $(\Omega,T_1,\dots,T_m)$, so every
event about the view is an event about them, and the distance between the two views is at most $\sqrt{\mathrm{KL}/2}=\frac{\sqrt
m}{2\sigma}\sqrt{\E[((\tslow{} V_L-s)^+)^2]}$, so $O_L$ is accepted with probability at least $1-\alpha$
minus this distance. Finally $(\tslow{} V_L-s)^+\le\tslow{} V_L\le\tslow{}\tilde V$ with $\tilde V\sim\Bin(k,p)$ the count with repetitions
(Lemma~\ref{lem:hits}(ii)), and $\E[\tilde V^2]=kp(1-p)+k^2p^2\le kp+k^2p^2$. If $s\ge\tslow{}\min\{k,L\}$, then
$X_i=0$ always, since $V_L\le\min\{k,L\}$, and the two views have the same law.

\emph{Matching.} By (a)--(b), $m=\lceil(32\sigma^2+8k\tslow^2)\ln(2/\min\{\alpha,\beta\})/g^2\rceil$ challenges give completeness $\alpha$ and false acceptance $\beta$. By (c), on the Gaussian instance,
$\alpha+\beta\le1/2$ forces $\frac{\sqrt m}{2\sigma}\tslow{}\sqrt{kp+k^2p^2}\ge\frac12$, so
$m\ge\sigma^2/(\tslow^2(kp+k^2p^2))\ge\sigma^2/(2(kp\tslow)^2)$ when $kp\ge1$. If $k\le M$ then
$\mu_L\ge kp/2$ (Lemma~\ref{lem:hits}(iii)); with $s\le\mu_L\tslow/2$, $g\ge\mu_L\tslow/2\ge
kp\tslow/4$; and with $\sigma^2\ge k\tslow^2$ the sufficient $m$ is at most
$640\,\sigma^2\ln(2/\min\{\alpha,\beta\})/(kp\tslow)^2+1$.
\end{proof}

\begin{proof}[Proof of Proposition~\ref{prop:fanout}]
Fix challenge $i$ and its history $\mathcal{H}_{i-1}$; the slow set $S_i$, with $|S_i|\ge L$, is
determined by it. Let $E_j$ be the event that round $j$ reads a line of $S_i$ not read in an earlier round,
and $\mathcal{G}_j$ the information generated by $\mathcal{H}_{i-1}$ and the addresses of rounds
$1,\dots,j-1$. Given $\mathcal{G}_j$, the set $U_j$ of lines of $S_i$ not yet read is known, and
$|U_j|\ge(L-\ell\nu)^+$, since at most $\ell\nu$ lines were read before; by Assumption~\ref{ass:ro-par} the
$\nu$ addresses of round $j$ are i.i.d.\ uniform and independent of $\mathcal{G}_j$, so
$\pi_j=\Prob[E_j\mid\mathcal{G}_j]=1-(1-|U_j|/M)^\nu\ge q$. If $q=0$ the claim is trivial. Otherwise let
$W_1,\dots,W_\ell$ be i.i.d.\ uniform on $[0,1]$, independent of everything else, and
$B_j=\mathbf 1_{E_j}\mathbf 1_{\{W_j\le q/\pi_j\}}$ (here $\pi_j\ge q>0$). Then $B_j\le\mathbf 1_{E_j}$, and
given $\mathcal{G}_j$ and $W_1,\dots,W_{j-1}$, which determine $B_1,\dots,B_{j-1}$, $B_j=1$ with
probability $\pi_j\cdot q/\pi_j=q$; so the $B_j$ are i.i.d.\ Bernoulli($q$), and
$Y=\sum_j\mathbf 1_{E_j}\ge\sum_jB_j\sim\Bin(\ell,q)$. Hence $\Prob[Y\le V^\star\mid\mathcal{H}_{i-1}]\le
\Prob[\Bin(\ell,q)\le V^\star]$. By Assumption~\ref{ass:fanout}, the floor is $\tau_H+\tslow Y-s$, which is at most
$\tau^\star=\tau_H+\Delta$ exactly when $Y\le V^\star$. Theorem~\ref{thm:deadline}(a) with
$a=\Prob[\Bin(\ell,q)\le V^\star]$ gives the product over the window.
\end{proof}

\begin{proof}[Proof of Proposition~\ref{prop:throughput}]
By Assumption~\ref{ass:throughput}, the floor is $V^{(i)}/\rho$, which is at most $\tau^\star$ exactly when
$V^{(i)}\le\rho\tau^\star$. The proof of
Lemma~\ref{lem:hits}(i) uses only that the $k$ addresses are i.i.d.\ uniform and independent of
$\mathcal{H}_{i-1}$, which Assumption~\ref{ass:ro-par} gives; so
$\Prob[V^{(i)}\le x\mid\mathcal{H}_{i-1}]\le A_L(x)$, and Theorem~\ref{thm:deadline}(a) with $a=A_L(\rho\tau^\star)$
gives $A_L(\rho\tau^\star)^m$. If $\mu_L\ge\rho\tau^\star/(1-\gamma)$, then $\rho\tau^\star\le(1-\gamma)\mu_L$ and
Lemma~\ref{lem:hits}(iii) gives $e^{-\gamma^2\mu_L/2}$.
\end{proof}

\begin{proof}[Proof of Corollary~\ref{cor:floor}]
By Lemma~\ref{lem:hits}(ii), $V_L$ is at most a count $\tilde V\sim\Bin(k,p)$. Since
$\tau^\star\ge\tau_H=k/\rho_H$, we have $\rho\tau^\star\ge k\rho/\rho_H\ge(1+\gamma)kp$, so, by Chernoff's
upper-tail bound, $1-A_L(\rho\tau^\star)\le\Prob[\tilde V>\rho\tau^\star]\le\Prob[\tilde V\ge(1+\gamma)kp]\le
e^{-\gamma^2kp/(2+\gamma)}$. For the window, $A^m\ge1-m(1-A)$ for $0\le A\le1$.
\end{proof}

\begin{proof}[Proof of Proposition~\ref{prop:regen}]
To serve $x_i$, the operator produces $p_i$ (time $t_p$) and then $E(\kappa,i,p_i)$ (time $t_E$,
which includes delivery); by assumption it can evaluate $E$. This replaces the
honest read, of time $t_{\mathrm{read}}$, and leaves the rest of the step (the hash of the line) as it
is, so the step takes $t_p+t_E-t_{\mathrm{read}}$ more time than with the read. This is
not the floor $\underline{\tau}_R$, which bounds the whole answer's time from below.
\end{proof}

\begin{proof}[Proof of Proposition~\ref{prop:seeded}]
The representation's answers are the honest answers, sent after the same processing times, so under
every schedule (or jitter) the auditor's view, the answers and their arrival times, has the same
distribution as with the honest operator, and every test accepts it with the same probability, at
least $1-\alpha$ (Definition~\ref{def:props}). It brings none of the stream across, so the stream reserves
none of the link.
\end{proof}

\begin{proof}[Proof of Proposition~\ref{prop:withheld}]
By the cap on fetching, the floor is $V^{(i)}/\rho$, where $V^{(i)}$ is the number of distinct slow readable lines
that the challenge's $k_{\mathrm{buf}}$ buffer reads select, so it is at most $\tau^\star$ only if $V^{(i)}\le\rho\tau^\star$. The readable lines and the slow ones among them
are fixed when the nonce is sent, and, given $\mathcal{H}_{i-1}$, the draws are independent and uniform on the
current set of $M_{\mathrm r}$ readable lines (which the auditor's coins determine). Given $\mathcal{H}_{i-1}$, pick $L$ slow readable lines; the number of
them visited is distributed as $V'$ and is at most $V^{(i)}$, as in Lemma~\ref{lem:hits}(i) with
$M_{\mathrm r}$ lines and $k_{\mathrm{buf}}$ draws; so $\Prob[V^{(i)}\le x\mid\mathcal{H}_{i-1}]\le\Prob[V'\le
x]$, and Theorem~\ref{thm:deadline}(a) gives the product. Lemma~\ref{lem:hits}(iii) with $M_{\mathrm r}$ and
$k_{\mathrm{buf}}$ gives the exponential bound. For the last claim, $V'$ is at most a
$\Bin(k_{\mathrm{buf}},L/M_{\mathrm r})$ count, $\rho\tau^\star\ge\rho\tau_H\ge(1+\gamma)k_{\mathrm{buf}}L/M_{\mathrm r}$,
and Chernoff's upper-tail bound and $A^m\ge1-m(1-A)$ give the claim, as in the proof of
Corollary~\ref{cor:floor}.
\end{proof}

\section{The Single Chain on Current GPUs}\label{app:chain}

Our single-chain bounds rest on Assumption~\ref{ass:penalty}. On current GPUs, we see four reasons why detection may be
weak. None of the figures below measures this challenge.

\emph{Rebuilt data.} Zeros, memory declared but not yet used, or the same weights on several GPUs can be rebuilt instead
of stored. If rebuilding a line costs about as much as reading it, freeing the line costs little time. This cost has
not been measured for a single chain (for parallel chains with a cheap pad, see \S\ref{sec:measured}).

\emph{Another processor.} A single chain is a race of latency, which the host processor may win. A global-memory read
on an H800 GPU takes 656 cycles on average in a benchmark, about 0.37\,$\mu$s at its maximum clock~\cite{luo2026hopper}.
In the pointer-chase benchmark of PoSME, a similar chain with a general-purpose hash, a step averaged about
5.9\,$\mu$s on the host processor and 82\,$\mu$s on an H100 with one GPU thread~\cite{posme2026}. And a DGX H100 server has 2\,TB of host
memory for 640\,GB of GPU memory~\cite{nvidia2026dgxh100}. The proposal asks for a hash that is efficient only on the
target GPU, but specifies none. If any processor lets a representation answer before $\tau_H(k)+\tslow V-s$, the
single-chain theorems give no guarantee.

\emph{Honest variation.} On that H800, cache misses take about 556 or 744 cycles, depending on the half of the level-2
cache, and the clock drops to 1170--1425\,MHz in a benchmark of continuous matrix instructions with random
inputs~\cite{luo2026hopper}. The range $\Delta$ must
cover this, and it may grow with $k$ and with load that the operator can induce.

\emph{Copying back.} An adversary may copy lines back once a challenge arrives. The single chain's cost law excludes this;
the throughput law of \S\ref{sec:parallel} covers it.

So whether a single chain can certify sub-percent hidden fractions on current GPUs is not known.

\section{Parallel Chains in More Detail}\label{app:parallel}

\paragraph{VerificationArena's design.} Each chain starts from a value derived from the nonce and its index. In each
round, it reads $\nu$ lines at addresses given by its current value, and hashes them into its next value. The verifier
checks sampled chains~\cite{sash2026arena}. The encoding mixes each block of $b_{\mathrm{blk}}$ bytes, intended so
that encoding one byte takes as long as encoding its block. On its H200 host, its documentation reports 3.30\,ms for the kernel that runs the chains, and a mean answer time of 3.84\,ms in the slowest honest run, without its slowest answer, measured with the inference engine's scheduling paused and two of the accelerator's processors reserved~\cite{sash2026arena}. Neither is
$\tau_H$, which includes all processing and excludes transport.

\paragraph{Fan-out within a round.} If the reads of a round overlap, a chain sees up to about $\nu$ times as many slow
rounds in the same time.

\paragraph{Routes and regeneration.} If only part of a line must cross a link, those bytes replace $b$ in the cap
$B/b$. For regeneration with an encoding that mixes lines in blocks, such as VerificationArena's,
Assumption~\ref{ass:throughput} counts blocks: a block is slow if none of its lines is in $\fast$, reading any of its
lines requires encoding the whole block, at most $\rho$ blocks per second, and $M$, $L$ and $V$ count blocks. An
encoding that rebuilds each line alone needs no such change. That one byte costs a whole block is part of the assumption, not a proven property. Blocks partly
in $\fast$, and mixes of routes for lines and for blocks, are not covered.

\paragraph{The length of a challenge.} The bound of Corollary~\ref{cor:floor} stays above $1-\varepsilon$ if also
$\gamma^2kp/(2+\gamma)\ge\ln(m/\varepsilon)$, which holds once the challenge is long enough. Comparing lengths needs the
same gap at each length; an upper bound on $\rho_H$ valid at every length, such as $B_{\mathrm F}/b$, gives it for small
enough $p$.

\paragraph{The size of the limit.} The bound $\rho/\rho_H\ge B/B_{\mathrm F}$ holds if each honest read moves at least $b$ bytes of $\fast$. Random
reads usually run below peak bandwidth, which raises $\rho/\rho_H$ above $B/B_{\mathrm F}$. Take an idealised sampler with VerificationArena's read count, $b=128$ bytes, and $\tau_H$ set,
hypothetically, to 3.30 or 3.84\,ms. Then $\rho_H$ is about $1.2$ or $1.1\times10^{10}$ reads per second, and with
64\,GB/s of the link, $\rho/\rho_H$ is about 4.1\% or 4.7\%. This is a substitution, not a statement about what
VerificationArena detects.

\paragraph{Filling the link.} If the operator could use only the unchecked part of the link, the lower bound would be
$(B-B_{\mathrm{str}})/B_{\mathrm{F}}$: $1/4800$, about 0.02\%, with 1\,GB/s. Over time, fetched lines must fit in the
unchecked bandwidth plus what the operator withholds of the stream (Lemma~\ref{lem:conservation}): with $\lambda$
challenges per second, sustaining a fraction $p$ of whole slow lines needs on average about $\lambda kpb$ bytes per
second, if a challenge fetches about $kp$ distinct lines (few repeated visits).

\section{The Encoding in More Detail}\label{app:encoding}

The encoding must do two things for the protocols. With one chain, rebuilding a line that is not stored must cost extra time; with many chains, all routes together must serve missing lines at a bounded rate (\S\ref{sec:encoding}, Proposition~\ref{prop:regen}, Conjecture~\ref{conj:seal}). At the same time, the workload must still be able to decode fast. This appendix describes an attack that an encoding must withstand, what cryptography already offers, and what remains open.

\paragraph{Seal stacking.} The seal-stacking attack of \S\ref{sec:encoding}~\cite{cryptonet2023sealstack} extends to
$n$ regions. Each region's plaintext is the encoding
of the previous one; the operator keeps only region $n$ and serves a line of region $j<n$ by undoing $n-j$ layers. If
each layer needs one encoded line per decoded line and decoding a line on its own takes $t_{\mathrm{dec}}$, this costs about $(n-j)t_{\mathrm{dec}}$, which can be far below $t_{\mathrm{seal}}$ when decoding is much faster than encoding. If these conditions do not hold, we know only how many layers must be undone, not what each costs. For a pad XORed onto each line, with no saved pad, decoding one line
costs as much pad work as encoding it. The attack works only if the operator knows one region's encoded values when it fixes the plaintext of the next. The two measures of \S\ref{sec:encoding} take that choice away.

\paragraph{XOR overlay.} An operator can encode its state honestly and then XOR data of its own onto it, keeping
$y_i=x_i\oplus w_i$ in place of the encoded line $x_i$. Unlike seal stacking, the overlay needs no choice of
plaintext, so fixing the plaintext in advance does not stop it. To read $w_i$ from $y_i$, the hidden work can rebuild
$x_i$ or use a saved copy. An encoding that is slow to rebuild slows only the reads that rebuild $x_i$. For each line
that a challenge reads, the operator can fetch $x_i$ from a slower tier, rebuild it (regeneration,
Proposition~\ref{prop:regen}), or remove $w_i$ from $y_i$. If $w_i$ is fetched in full from a slower tier, this moves
as many bytes as fetching $x_i$, and the overlay is offloading with a mask. If $w_i$ can be recomputed quickly, a slow
encoding does not delay the answer. How much hidden work such data can support is open.

\paragraph{Incompressible encodings.} An incompressible encoding can be decoded by anyone, yet no efficient procedure
can keep it in much less space and later recover it exactly~\cite{moran2020incompressible}; a variant gives proofs of
replicated storage without timing assumptions~\cite{damgard2019replicated}. A timed guarantee exists for
storage~\cite{cecchetti2019pies}: an efficient adversary whose whole preprocessed state has size at most a fraction $1-\varepsilon$ of
the encoding, and that must return a random encoded block within a bound on sequential rounds of parallel oracle
queries, succeeds with probability little
more than $1-\varepsilon$. It rests on a depth-robust graph and a conjecture about a pebbling game. In one CPU benchmark,
with depth robustness assumed heuristically, decoding a 256\,KiB file took 300\,ms with 13 threads~\cite{cecchetti2019pies}. This figure says nothing about how fast decoding would be on an accelerator. For model weights, a recent proposal rotates them in a direction that the operator does not choose. The rotation is meant to scramble the hidden structure that compressed storage could exploit, so that exploiting it
becomes costly or detectable. The proposal leaves compressibility along the hidden dimension open, and expects timed memory challenges to remain necessary for one gap~\cite{cankaya2026forcing}.

\paragraph{Timed against untimed.} In SASH's design~\cite{sash2026memexh}, the operator decodes, so it knows the plaintext and the seed. An encoding such as VerificationArena's, the plaintext XOR a pad from the seed and the block's
position~\cite{sash2026arena}, is therefore not incompressible in the untimed sense: all-zero filler can be rebuilt from the seed. What matters instead is time: the routes' throughput for many chains (Assumption~\ref{ass:throughput}), and the time of one line
from scratch (Conjecture~\ref{conj:seal}). Unlike the timed guarantee for storage, the conjecture does not cover what an
operator can do with retained intermediate results. A representation that keeps such data would need a bound on its
storage, and a sealed encoding would not by itself establish the cost law. VerificationArena's encoding aims at a per-access form:
reading one byte of a block that was not kept should cost the whole block's encoding. Its documentation says that it is
custom and has had no cryptographic review~\cite{sash2026arena}, and whether it meets the timed requirement is open. We know of no encoding with a timed guarantee whose decoding has been shown fast enough for an accelerator's workload.
In Amodo Design's prototype, decoding Sloth-encoded weights during inference cut the throughput of deterministic
inference 4.47-fold at 256 concurrent requests. The encoding's slowness rests on four unproved assumptions, among them
that one word computed without precomputation has no shortcut, and that lookup tables do not make encoding on demand
fast enough~\cite{amodo2026memacct}.

\section{The Link in More Detail}\label{app:link}

\paragraph{VerificationArena's rate rule.} The rate is counted up to about the last timed challenge, on a clock with
credit for the auditor's own stalls; a further rule checks the rate between the first and the last buffer position that the
operator reports with its answers~\cite{sash2026arena}. The stamp that counts can be later than the moment the
auditor sees a signal: it is moved forward to at least a fixed lead after the auditor announces which piece to copy, and to at least a minimum spacing after the previous stamp, up to a cap. A stall longer than 5\,ms is credited only beyond a fixed allowance for pieces in flight.

\paragraph{The three conditions in full.} (a) In VerificationArena, the verifier sends the 32\,MiB chunks of a
64\,GiB random pool in host memory, in a fixed, repeating order~\cite{sash2026arena}. Content that the accelerator still
holds from an earlier pass need not cross the link again, so auditor origin alone does not show that repeated content
crosses anew. A stream from another accelerator could arrive over a direct link, and would then test that link.

(b) A readable line is a buffer position, with the content that the honest operator holds there from the nonce to the
deadline. The operator learns the readable lines at the latest with the nonce; the reads are drawn with replacement,
given the whole history. A line partly in $\fast$ is not slow, so an operator that keeps part of every line is not
covered.

(c) The $V$ slow lines must cross the link whole, $b$ bytes each, between the receipt of the nonce and the handoff.
Only a minimum service of the stream, disjoint from these fetches, would allow the smaller cap $(B-B_{\mathrm{str}})/b$.

\paragraph{The limit.} The limit $(\rho/\rho_H)(k/k_{\mathrm{buf}})$ bounds what the bound can certify; it is not a
threshold above which it certifies. If $\rho\tau^\star\ge M_{\mathrm r}$, the bound certifies nothing. If few reads fall
in the buffer, the limit can exceed 1.

\paragraph{Slow share and withheld share.} Let $\omega$ be the share of the stream's bytes withheld over a period. It
differs from the slow share at a nonce: part of a line can be withheld, readable lines need not represent the buffer,
and fetched lines cross the link. We do not analyse how challenge times relate the two. Conditionally, if
$\omega\le B/B_{\mathrm{F}}$, Lemma~\ref{lem:conservation} caps the operator's own traffic at
$B-B_{\mathrm{str}}+(B/B_{\mathrm{F}})B_{\mathrm{str}}$, at most twice the unchecked bandwidth when
$B_{\mathrm{str}}B/B_{\mathrm{F}}\le B-B_{\mathrm{str}}$. This is not a bound on every operator that passes. For the
buffer's freshness, whether a slot is deviating is determined when the slot starts.

\section{Measurements in More Detail}\label{app:measured}

\paragraph{Server and runs.} We used one server with eight H100 SXM GPUs (80\,GB each) and two processor sockets (224 logical processors, 208 of them available to our jobs). In the first campaign, one other job (two processors, no GPU) shared the
server; the later tests had it reserved. SASH's rebuild benchmark did not have the server to itself: it had 16
processors, and one other job was running when it started. Each GPU test used one H100 to answer, though not always the same card; the host tests of Table~\ref{tab:separation} and the first neighbouring-GPU tests used the same one. At every launch that we sampled, the measuring GPU ran at 1{,}980\,MHz with no throttle reason; we sampled the clock and did not monitor it continuously. For SASH's benchmark we took no samples at launch, only before it (345\,MHz, idle) and after it (1{,}980\,MHz).

\paragraph{Routing (Table~\ref{tab:separation}).} The state is 60\,GiB. The program marks a nominal share $p$ of the
line addresses by a threshold on a hash of the address. Reads of marked lines go to a full copy of the state in pinned
host memory or on the neighbouring GPU; the state stays in the measuring GPU's memory. Averaged over the 100 launches of
a setting, the share of reads that went to the copy is within 0.02 percentage points of $p$. To check the test program, an independent Python program replayed one measured challenge per shape, share and clock, and found the same answers and the same counts of routed reads (48 of 48 for host memory, 80 of 80 for the neighbouring GPU).

\paragraph{Clocks and statistics.} \emph{Service time} is measured by GPU events around the work. Before each timed launch, the GPU runs a hold kernel while the host enqueues the work, so service time leaves out the launch path and the host's wake-up. Launches in which the host was not ready in time are discarded; there were none in the runs of Table~\ref{tab:separation}. No timer outside the test program sees this interval. \emph{Response time} is measured by the host, from the moment a warm process receives the challenge to the moment the answer can be read. Service and response times come from separate launches with fresh challenges. Table~\ref{tab:separation} uses service time and compares the fastest of 100 routed launches with the slowest of 100 honest launches of the same shape. This compares two samples on one clock; it is neither a deadline nor a detection probability. In the table, $\hat\rho_H$ is $k$ divided by the median honest service time. A
single-read time is the median of the 100{,}000 individual read estimates of a setting (5 launches of 20{,}000
dependent reads), from cycle counts with the timer's cost subtracted and converted with the launch's mean time per
cycle; the own-memory and neighbouring-GPU values use a 60\,GiB region. The rates in the `Routes' and `A neighbouring GPU' paragraphs of
\S\ref{sec:measured} come from one throughput sweep: for each route, the largest configuration median of three launches, in line visits per second
timed by the GPU (GPU routes) or by the complete answer (the 32-thread processor route). A later sweep of the processor route with 208 threads on 208 logical processors reached $8.1\times10^{8}$ line visits per second at 64 bytes (median of three launches). The two sweeps ran on different days and are not like for like.

\paragraph{Processors.} The processor program had 208 threads, allowed on 208 of the 224 logical processors and not pinned one to each. For each
of 27 shapes (64, 128 and 256 bytes; 1, 8 and 64 reads per round; 1{,}024 to 131{,}072 chains), the comparison divides
its best median time (10 launches per setting) by the GPU's best median warm response time on the same shape, measured
in the first campaign.

\paragraph{Batched fetches.} The batched program used 103 pinned gather threads on the GPU's socket, which also polled
during its runs with nothing routed. It kept the GPU allocation in place but reversibly scrambled the marked slots, and
read marked lines from the host copy. Its gather rate is a configuration median of ten deliveries of verified lines,
timed by the host. The batched responses compared in \S\ref{sec:measured} were timed on the host: 100 per setting, or
20 at 131{,}072 chains; every answer was compared with a GPU reference (a separate run of the challenge on separate buffers), and
selected chains with an independent Python program.

\paragraph{Outside auditor.} The auditor ran on another node of the same cluster and timed the
round trip of each challenge; the server also recorded its receive and send times and the GPU span. Each session (one
shape in one run) had 4 blocks of 100 challenges per share, a random wait with mean 50\,ms before each challenge, and
the honest blocks at fixed places in the plan. The server's \emph{GPU span} is taken by GPU events recorded
around the enqueued work, with no hold, so it can include gaps while the GPU waits for the host to enqueue work. Three neighbour runs and two host runs had \emph{polling} on: both sides polled for messages instead of sleeping. With polling off, 95 of 96 honest block medians were 1.1 to 2.3\,ms (one was
4.61\,ms); with polling on, all 80 were 0.47 to 1.05\,ms. On the auditor's clock, the smallest detected share was not consistently lower with polling on; on the server's GPU span it was lower or equal in every shape. For the group rule, each block was split into
ten non-overlapping groups of 10 consecutive answers. A delayed answer is one whose round trip minus the server's own
time exceeds 3\,ms; a stretch is at least 10 of them with at most 5 others between them. The earlier runs had 63 stretches, about 2\,s long and usually about 30.7\,s apart, mostly on the way to the server. One later run had 44 without that pattern, and two others had one each. We do not know their source. Offline, we recomputed a sample of 24 answers per session from the reference.

\paragraph{The neighbouring GPU.} The neighbour was reached through GPU peer access; in each campaign, the host and neighbour
tests used the same answering H100. In the first run, set up as for Table~\ref{tab:separation}, the first detected shares were 1\% ($b=64$, $\nu=64$), 3\%
($b=64$, $\nu=8$), 3\% ($b=128$, $\nu=8$) and 20\% ($b=128$, $\nu=64$), against ratios $\hat\rho/\hat\rho_H$ of 22,
83, 50 and 20\%; tested shares also included 20, 30, 50 and 90\%. From another machine (six runs), a share was detected only at 50 to 90\% (50\% only with groups of 10, never with single answers), on two of the four shapes and not in
every run, and with 8 reads per round not at all. Part of this loss already shows on the server's GPU span in the same sessions, so the network is not its only cause. On the GPU span, single neighbour answers were detected on
$b=64$, $\nu=64$ at 3\% (polling on) or 50\% (polling off), on $b=128$, $\nu=8$ at 10 to 30\% or not at all, and on
$b=64$, $\nu=8$ never. In the first run, the three shapes with fewer bytes per round were detected at smaller shares than the largest one; this order did not come back in these sessions. The sessions also differed from the first run: the GPU span has no hold before the work, and the timer, the sample size, the schedule and the run conditions all changed.

\paragraph{Link stream.} We made one run on one H100, timed by the GPU's own timer, with 100 answers per setting and shape in 4 blocks of 25.
A quarter of each round's reads went to the newest 64 complete chunks of a ring of 128. The readable chunks followed
the head published by the streamer on the server; an outside auditor would have to fix them from what it sent
(\S\ref{sec:link}, condition (b)). As controls, we ran with no stream at all, and with a stream paced like the adversary's but skipping nothing.

\paragraph{Slowdowns in Table~\ref{tab:glance}.} Each slowdown divides two medians on one clock.
Except for the processors, the share was 1\%. For
host memory read by the GPU, the medians were 1.780 against 0.218\,ms. From another machine they were 3.47 against 2.06,
2.34 against 0.80, 3.58 against 2.05, 2.21 against 0.77 and 3.22 against 1.70\,ms in the five runs. On the GPU span of
the same runs, the ratio was 5.2 to 7.8. Batched fetches took 2.59\,ms against 0.253\,ms for the honest program on the
host clock, and the plain read about 1.8\,ms in the same run. At 3\%, batched fetches took 3.12\,ms and the plain read
about 4.9\,ms, and at 10\% 3.74\,ms against about 15.9\,ms. The neighbouring GPU took 0.234 against 0.222\,ms in the first run. With 1\% of the stream's chunks skipped,
the median of all 100 answers was 0.259\,ms against 0.256\,ms honest, and that of the 40 answers that read a skipped
chunk 0.316\,ms. On the main challenge, the processors' best median was 4.40\,ms against the GPU's 0.233\,ms. The cheap
formula took 0.2256 against 0.2190\,ms. In SASH's benchmark, 1\% took 31.2\,ms against 6.15\,ms with everything stored.

\end{document}